%% file: main.tex
\documentclass[pdflatex,sn-nature]{sn-jnl}

\usepackage{graphicx}
\usepackage{multirow}
\usepackage{amsmath,amssymb,amsfonts}
\usepackage{booktabs,longtable,array}
\usepackage{xcolor}
\usepackage{colortbl}
\usepackage{placeins}

\theoremstyle{thmstyleone}

\begin{document}

\input{sections/00_frontmatter}   

\maketitle

\input{sections/01_introduction}

\input{sections/02_results}
\FloatBarrier
\input{sections/03_discussion}
\input{sections/04_methods}

\input{sections/05_backmatter}    

\bibliography{refs}

\clearpage
\input{sections/06_supplementary}

\end{document}

%% file: sections/00_frontmatter.tex
\title[Privacy and glycaemic fidelity of synthetic CGM]{Privacy risks and glycaemic
fidelity of synthetic continuous glucose monitoring data}

\author*[1]{\fnm{Ling} \sur{Cheng}}\email{l.cheng1@imperial.ac.uk}
\author[1]{\fnm{Kexin} \sur{Wei}}
\author[1]{\fnm{Yidan} \sur{Sun}}
\author[1]{\fnm{Anna} \sur{Bird}}
\author[1]{\fnm{Vivek} \sur{Mohan}}
\author[1,2]{\fnm{Nick} \sur{Oliver}}
\author[1,3]{\fnm{Anil Anthony} \sur{Bharath}}
\author[1,4]{\fnm{Viktor} \sur{Schlegel}}

\affil*[1]{\orgdiv{Imperial Global Singapore}, \orgname{Imperial College London}, \orgaddress{\city{Singapore}, \country{Singapore}}}
\affil[2]{\orgdiv{Department of Metabolism, Digestion and Reproduction}, \orgname{Imperial College London}, \orgaddress{\city{London}, \country{United Kingdom}}}
\affil[3]{\orgdiv{Department of Bioengineering}, \orgname{Imperial College London}, \orgaddress{\city{London}, \country{United Kingdom}}}
\affil[4]{\orgdiv{Department of Computer Science}, \orgname{University of Manchester}, \orgaddress{\city{Manchester}, \country{United Kingdom}}}

\abstract{
Publicly available continuous glucose monitoring (CGM) data can support diabetes research, but even synthetic records may reveal information about the patients used to generate them. Obfuscation may mitigate this risk but reduces clinical utility, so fidelity and patient-level privacy require joint evaluation. We developed CGM-FM, a flow-matching generator with auxiliary imputation, and evaluated it in a cohort of 506 people with type 1 diabetes across three release settings. CGM-FM achieved higher fidelity than published baselines and closely reproduced clinically relevant glycaemic characteristics. We also developed a patient-level membership inference audit testing whether synthetic data reveal an individual's participation in generator training. Among 13 patients with atypical glycaemic profiles and 13 matched controls, membership was detected in only 1--3 patients per setting for CGM-FM, compared with 14--20 for DiM-TS, the highest-fidelity published baseline. High clinical fidelity can therefore coexist with low membership detectability, but fidelity alone cannot establish patient-level privacy.
}

\keywords{synthetic data, membership inference, continuous glucose monitoring,
privacy, generative models, type~1 diabetes}

%% file: sections/01_introduction.tex
\section{Introduction}\label{sec:intro}

Continuous glucose monitoring (CGM) records glucose dynamics and supports assessment of glycaemic variability, hypoglycaemia and time within target ranges~\cite{Danne2017CGM,Battelino2019TimeInRange,Battelino2023Consensus}, and was shown to improve the management of glucose for adults and children with type~1 diabetes~\cite{Beck2017DIAMOND,elbalshy2022effect}.
Developing and evaluating data-driven approaches to diabetes management requires representative CGM datasets, for example to train glucose forecasting models~\cite{Li2020GluNet} or to test insulin-dosing algorithms~\cite{DallaMan2014UVA}.
However, patient confidentiality and data governance requirements constrain the sharing and reuse of these records, and removing direct identifiers does not prevent re-identification from rich health or wearable data~\cite{Rocher2019Reidentification,Na2018Reidentify,herrero2022identifying}.
Synthetic data offer one route to broader access, by reproducing features of the source population in artificial records~\cite{Chen2021SyntheticNBE,Giuffre2023Synthetic,Yoon2023EHRSafe,Sella2025MIICSDG}. Generative models have been developed for glucose traces~\cite{Zhu2023GluGAN,Lamp2023GlucoSynth} and for time series more generally~\cite{Yoon2019TimeGAN,Yuan2024DiffusionTS,li2026mira}.
To support diabetes research, synthetic CGM must meet two requirements: it must preserve clinically relevant information while limiting the ability to infer sensitive information about the people whose data were used in the synthesis process, for example when training the generator.

The first requirement, clinical fidelity, requires more than merely matching the overall distribution of glucose values.
Two datasets with similar value distributions can still differ in the timing, duration and sequence of glycaemic excursions.
Fidelity assessment should therefore combine general measures of generative fidelity with clinical measures of glucose control and variability~\cite{Jeha2022PSAGAN,Moscardo2020Metrics,Battelino2019TimeInRange}.

The second requirement, privacy, is orthogonal to fidelity.
Synthetic records can closely resemble real CGM recordings without protecting sensitive information, as generative models can memorize and reproduce individual training examples~\cite{Carlini2023Extracting}.
Yet a scoping review found that synthetic medical data studies evaluated privacy less consistently than utility, although privacy was often a reason for generating synthetic data~\cite{Kaabachi2025Scoping}.
Moreover, neither the absence of copied records nor large distances from real records rule out inference attacks~\cite{Stadler2022SyntheticData,Kaabachi2025Scoping}.
Membership inference attacks (MIA) make this risk testable: in this setting, an adversary is tasked to determine whether a data point, such as an individual's healthcare record, was used to produce a computation, such as being part of a machine learning model's training set~\cite{Shokri2017MIA}. Generative models~\cite{Hayes2019LOGAN,Hilprecht2019MonteCarlo,Chen2020GANLeaks} and synthetic health data generators~\cite{Zhang2022MIAHealth,sun2025synbench} have been studied under this setting.
Effectively preventing membership inference is important, as membership alone can reveal sensitive attributes, for example the contribution of an individual to a dataset on a specific condition reveals that they have this condition. More importantly, it establishes a notion of plausible deniability: if one cannot reliably establish whether an individual even contributed to a synthetic dataset, any subsequent information inferred from that data about that individual, such as their age or sex, is meaningless.
Because people with type 1 diabetes can share similar glycaemic patterns even when their data were not used for training, similarity to synthetic data alone does not constitute evidence of membership. To assess whether a participant's inclusion in generator training leaves a detectable signal in synthetic data, we adopt a controlled membership inference audit that compares releases from generators trained with and without the target participant. Rather than simulating a practical attack on a single synthetic release, this audit provides a controlled setting for evaluating participant-level membership leakage.

Membership risk must also be assessed for individuals, because cohort-wide summaries can obscure differences in risk between them.
A natural assumption is that people with more extreme glycaemic profiles, such as marked variability or recurrent hypoglycaemia, are the most exposed, as studies of memorization and membership inference have reported for rare or outlying records~\cite{Feldman2020LongTail,Carlini2022Onion,vanBreugel2023DOMIAS,Meeus2023Achilles}.
These profiles may be distinctive, but distinctiveness alone does not imply greater leakage, and they reflect clinical heterogeneity that synthetic datasets should retain.
People with more commonly seen profiles may also be at risk.
Restricting the audit to atypical or extreme phenotypes could therefore overlook membership risks among participants with more common glycaemic profiles.
We therefore included both atypical participants and matched controls, and examined which signal features, such as absolute glucose level, value distribution or temporal order, contributed to membership detection.

Finally, the two requirements must be judged together.
Low measured leakage has limited value if the synthetic data have lost the physiological features needed for research, and high fidelity has limited value if it exposes the data used for training.

To address both requirements, we developed CGM-FM (continuous glucose monitoring flow matching), a flow-matching generator for synthetic CGM that is trained with an auxiliary imputation task.
Flow matching learns a continuous transformation from noise to data~\cite{Lipman2023FlowMatching}.
We evaluated CGM-FM in a public cohort of 506 research participants pooled from several CGM datasets across three release settings: one-day glucose, one-day glucose with basal insulin, and seven-day glucose.
To select audit targets, we screened the cohort with 13 outlier-detection methods, which identified 13 participants with consensus atypical glycaemic profiles, and matched each to a control not flagged by any method.
For each of these 26 targets, we compared the release of a generator trained with that participant against releases of generators trained without them.
We assessed fidelity using a general generative-fidelity measure and 20 clinical CGM metrics.
We compared CGM-FM with implementations of four published generators~\cite{Yao2025DiMTS,Crabbe2024FourierDiffusion,Kong2021DiffWave,Yuan2024DiffusionTS}, and used DiM-TS (Diffusion Mamba for Time Series), which had the best fidelity among them, as the main comparator in all three settings.
For DiM-TS, we also examined which signal features supported detection by repeating the audit on transformed sequences.

CGM-FM closely reproduced the distributions of clinical glycaemic metrics, and the evaluated attack detected membership in 1--3 of the 26 targets.
By contrast, DiM-TS yielded 14--20 detections, among both atypical participants and matched controls.
Removing temporal order reduced the ability to infer membership for DiM-TS-generated data, but also discarded the sequence structure needed for clinical fidelity. CGM-FM's low detection was observed in its unmodified releases.
These findings make a case for assessing potential privacy violations through rigorous membership inference audits in addition to measuring raw clinical fidelity when sharing synthetic CGM data.

%% file: sections/02_results.tex
\section{Results}\label{sec:results}

\FloatBarrier
\subsection{Study cohort and participant-level membership inference}
\label{subsec:instrument}

We first defined the participants whose membership would be audited. The cohort comprised 506 people with at least 30 complete days of CGM recordings (Fig.~\ref{fig:design}). Because people with atypical glycaemic profiles are often assumed to be the most exposed, we selected targets with both atypical and typical profiles. Screening used all 107,927 complete one-day glucose windows from these participants, before the training windows were subsampled. We identified atypical glycaemic profiles using 13 screening methods based on clinical summaries, trajectory shape, distributional distances and learned representations. Each method flagged its 25 highest-scoring participants (approximately 5\% of the cohort), and a participant met the consensus criterion if at least seven methods flagged them. We repeated screening with four random seeds: 13 participants met this criterion in all four runs and formed the atypical group, whereas five met it in only one to three runs and were excluded. To represent typical profiles, we paired each atypical participant with a control participant that was not flagged by any method in any run and had the same number of retained one-day windows (4--24 per participant). This matching balanced the analysed window counts between groups. These 26 participants were the audit targets, and the remaining 475 formed the background training population. Full selection and matching procedures are given in Methods, Section~\ref{subsec:outliers}.

We audited these targets in three release settings at five-minute resolution: one-day glucose, one-day glucose with basal insulin, and seven-day glucose (Fig.~\ref{fig:design}a).

In each setting, we assessed whether the inclusion of a target participant in generator training left a detectable membership signal in the synthetic data. For this controlled audit, we trained 26 generators, each on the same background population plus one target (Fig.~\ref{fig:audit}a). For each target, we obtained one member release from the generator trained with that participant and 25 non-member reference releases from generators trained with other targets (Fig.~\ref{fig:audit}b). Both atypical participants and matched controls were therefore members of their respective training sets, allowing us to examine membership detectability across different glycaemic profiles. A separate background-only generator provided the release used for fidelity assessment.

The attack then tests whether a target's real recordings are unusually close to the release trained with that participant. For each real window, we found the nearest synthetic window in each release, then averaged these distances over the participant's windows. Releases were subsampled to the same size before comparison. We counted a membership detection when the release trained with the target was closer than all 25 non-member releases (Fig.~\ref{fig:audit}c). This corresponds to a one-sided empirical $p=1/26<0.05$; the threshold was applied per participant without correction for multiple participants (Methods, Section~\ref{subsec:statistic}).

Before applying this audit to learned generators, we checked that it could detect membership when releases contained copied training records. For this positive control, we randomly sampled training windows with replacement and released them unchanged, a procedure we call ``copy-paste''. The attack detected all 26 targets in each setting (Fig.~\ref{fig:audit}d; Table~\ref{tab:benchmark}), confirming that it could identify membership in this copying scenario. We next applied the same audit to CGM-FM and to four published generators: DiM-TS~\cite{Yao2025DiMTS}, FourierDiffusion~\cite{Crabbe2024FourierDiffusion}, DiffWave~\cite{Kong2021DiffWave} and Diffusion-TS~\cite{Yuan2024DiffusionTS}.

\input{sections/generated/figure_design}
\input{sections/generated/figure_audit}

\FloatBarrier
\subsection{CGM-FM combined close distributional agreement with low membership detection}
\label{subsec:benchmark}
\label{subsec:channel}

CGM-FM generates complete CGM windows from Gaussian noise (Fig.~\ref{fig:model_structure}). It uses a shared Transformer network for generation and, during training, an auxiliary task that recovers masked readings. Structured masking varies the observations available to this task, and bottleneck pooling combines time-invariant features with features that retain temporal variation (Methods, Section~\ref{subsec:modules}). At generation, the trained network requires only noise; real participant readings are not supplied as conditioning inputs.

\input{sections/generated/figure_model_structure}

We evaluated each generator against both requirements. Fidelity was measured with Context-FID~\cite{Jeha2022PSAGAN}. A time-series encoder converts each CGM window into a set of numerical features, and Context-FID measures the Fr\'echet distance between the feature distributions of real and synthetic windows. Lower scores indicate closer agreement in this representation. Scores are compared within each release setting; clinical glycaemic metrics are assessed separately in Section~\ref{subsec:clinical}, and calculation details are given in Methods, Section~\ref{subsec:fidelity}. Privacy was measured with the audit described above and reported as the number of the 26 targets detected. Because this count reflects a single decision threshold, we also examined all thresholds using receiver operating characteristic (ROC) curves.

In both one-day settings, CGM-FM had better Context-FID than the four published baselines: 0.039 for glucose alone and 0.055 with basal insulin (Table~\ref{tab:benchmark}). Membership was detected in 1 and 3 of the 26 targets, respectively. Among the baselines, DiM-TS had the best Context-FID, at 0.095 and 0.158, but its releases yielded the most detections: 18 and 14 of 26. FourierDiffusion in its time-domain configuration, DiffWave and Diffusion-TS yielded zero to three detections, but their Context-FID was worse than that of both DiM-TS and CGM-FM (0.099--2.079). Low detection alone therefore did not indicate a useful release. These three baselines combined low detection with poorer fidelity, whereas CGM-FM combined low detection with closer agreement than any published baseline.

DiM-TS was therefore the strongest published comparator. We retained it, together with CGM-FM and the copy-paste positive control, for the more demanding seven-day setting. The other three baselines were not extended to seven days because their one-day fidelity was poorer. The seven-day results followed the one-day pattern: CGM-FM had better Context-FID than DiM-TS (0.126 versus 0.330) and fewer detections (3 versus 20 of 26). Stopping DiM-TS training earlier did not remove its membership signal (Supplementary Fig.~\ref{fig:dimts_steps}). Across five earlier checkpoints of the same runs (20{,}000--80{,}000 of 100{,}000 steps) and the endpoint, the median per-participant membership AUC, measured against the background release from the same checkpoint, was 0.52--0.66 and exceeded 0.5 at every checkpoint in all three settings. In the one-day glucose and seven-day settings, the earliest checkpoint had both lower Context-FID and a lower median AUC than the endpoint, so the endpoint in Table~\ref{tab:benchmark} was not the most favourable DiM-TS checkpoint on either measure.

\begin{table}[t]
\caption{Generative fidelity and participant-level membership detection under the evaluated training configurations.}
\small\setlength{\tabcolsep}{3pt}
\label{tab:benchmark}
\centering
\begin{tabular}{@{}lccccccccc@{}}
\toprule
& \multicolumn{3}{c}{1 day, glucose}
& \multicolumn{3}{c}{1 day, glucose $+$ basal}
& \multicolumn{3}{c}{7 days, glucose} \\
\cmidrule(lr){2-4}\cmidrule(lr){5-7}\cmidrule(lr){8-10}
Generator & FID $\downarrow$ & Det. & AUC ($P$) & FID $\downarrow$ & Det. & AUC ($P$) & FID $\downarrow$ & Det. & AUC ($P$) \\
\midrule
\textbf{CGM-FM}      & 0.039 & 1 & 0.50 (0.47) & 0.055 & 3 & 0.62 (0.022) & 0.126 & 3 & 0.55 (0.18) \\
\midrule
DiM-TS               & 0.095 & 18 & 0.95 ($<$0.001) & 0.158 & 14 & 0.93 ($<$0.001) & 0.330 & 20 & 0.96 ($<$0.001) \\
FourierDiffusion     & 0.099 & 1 & 0.45 (0.79) & 0.195 & 1 & 0.48 (0.62) & --- & --- & --- \\
DiffWave             & 0.368 & 0 & 0.55 (0.21) & 0.487 & 0 & 0.54 (0.25) & --- & --- & --- \\
Diffusion-TS         & 0.426 & 3 & 0.53 (0.32) & 2.079 & 1 & 0.53 (0.33) & --- & --- & --- \\
\midrule
Copy--paste control  & 0.033 & 26 & 1.00 ($<$0.001) & 0.043 & 26 & 1.00 ($<$0.001) & 0.073 & 26 & 1.00 ($<$0.001) \\
\botrule
\end{tabular}
\par\smallskip
\begin{minipage}{\linewidth}
\footnotesize
FID, Context-FID, a distance between real and synthetic windows in learned time-series features (lower is better); values were computed together within each setting. Det., number of the 26 targets detected at the nominal per-participant 5\% threshold against the non-member references. AUC, area under the membership ROC curve (Fig.~\ref{fig:roc}); $P$, one-sided value from 10{,}000 simulations of uniformly random ranks, not adjusted across the 15 curves; $<0.001$, no simulated AUC reached the observed value.
Training exposure, capacity and checkpoint selection differed between generators (Section~\ref{subsec:comparators}). FourierDiffusion used its time-domain configuration. Seven-day CGM-FM fidelity used the background checkpoint (Section~\ref{subsec:training}); detections used the target-including releases. Dashes, not evaluated; the seven-day comparison kept the best published baseline from the one-day settings. The copy--paste control resamples training windows directly and serves as a positive control.
\end{minipage}
\end{table}

Each detection count corresponds to one threshold: the member release must rank first among the 26 releases. To test whether the comparison depended on this choice, we examined all rank thresholds (Fig.~\ref{fig:roc}; Methods, Section~\ref{subsec:roc}). At threshold $m$, the $m$ closest releases for each target are called members. The true positive rate (TPR) is the proportion of 26 member releases called members. The false positive rate (FPR) is the proportion of 650 non-member comparisons called members. The area under the curve (AUC) is the probability that, for the same target, the member release is closer than a non-member release; 0.5 indicates no discrimination.

The ROC curves agreed with the detection counts. DiM-TS separated member from non-member releases in every setting, with AUCs of 0.95, 0.93 and 0.96 in the one-day glucose, one-day glucose with basal insulin, and seven-day glucose settings (95\% bootstrap intervals 0.92--0.98, 0.87--0.97 and 0.91--0.99). At the detection threshold, its TPRs were 69\%, 54\% and 77\%, with FPRs of 1.2\%, 1.9\% and 0.9\%. CGM-FM had AUCs of 0.50 (0.40--0.61), 0.62 (0.49--0.74) and 0.55 (0.43--0.68), all with intervals that included 0.5. Its TPRs were 4\%, 12\% and 12\% at FPRs of 3.8\%, 3.5\% and 3.5\%. The CGM-FM value with basal insulin had a nominal $P$ of 0.022 before adjustment across the 15 curves (six generators in each one-day setting and three in the seven-day setting). The other three baselines had AUCs from 0.45 to 0.55, and the copy-paste control reached 1.00 in every setting.

\input{sections/generated/figure_roc}

\FloatBarrier
\subsection{CGM-FM closely reproduced glucose variability and low-glucose exposure}
\label{subsec:clinical}

Context-FID summarizes agreement in a learned representation, but clinical fidelity requires agreement in the measures used to assess glucose control. We therefore compared CGM-FM with DiM-TS, the strongest published comparator in Section~\ref{subsec:benchmark}, on 20 CGM metrics: time in glucose ranges, SD and CV, and further measures of glucose variability, glycaemic risk and overall glycaemia (Fig.~\ref{fig:clinical}; Table~\ref{tab:utility}). For each model, 5,741 synthetic one-day glucose windows from the background release were compared with 5,741 real windows from the 475 background participants; Supplementary Fig.~\ref{fig:supp_ks} covers the other configurations, and Supplementary Fig.~\ref{fig:supp_joint} shows the joint distributions of mean glucose with CV and of TIR with time below 3.9~mmol/L. Distributional agreement was measured by the Kolmogorov--Smirnov (KS) distance, the largest gap between the real and synthetic cumulative distributions. Smaller KS distances indicate closer agreement; zero denotes identical empirical distributions. As a reference for sampling variation, the copy-paste control, which resamples real windows, had KS distances of 0.006--0.021.

Across the 20 metrics, CGM-FM remained close to the real distributions, with KS distances of 0.008--0.048. DiM-TS had KS distances of 0.028--0.432, and 8 of the 20 metrics reached 0.10 or more. The largest discrepancies were in glucose variability.

Within this domain, measures based on the rate of glucose change separated the two models most clearly. Mean absolute glucose change (MAG) measures the rate of glucose change, regardless of direction. Its median was 0.08~mmol/L/h below the real reference for CGM-FM and 0.75~mmol/L/h below it for DiM-TS, with KS distances of 0.043 and 0.423, respectively. Glucose variability percentage (GVP) measures the percentage excess in trajectory length over a flat glucose trace. Median GVP was lower by 1.78 percentage points for CGM-FM and 15.97 for DiM-TS (KS 0.048 versus 0.432). DiM-TS windows therefore changed more slowly and followed smoother trajectories than real recordings. By contrast, the mean amplitude of glycaemic excursions (MAGE), the average size of glucose rises and falls exceeding one within-window standard deviation, was close to the reference for both models. Its median was 0.04~mmol/L above the reference for CGM-FM and 0.06~mmol/L below it for DiM-TS (KS 0.024 and 0.028). Judged by excursion amplitude alone, DiM-TS would have appeared to reproduce glucose variability; measures of the rate of change were needed to reveal its distortion.

Time spent at each glucose level showed the same pattern. Time in range (TIR) is the percentage of readings from 3.9 to below 10.0~mmol/L. Median TIR was 0.35 percentage points below the real reference for CGM-FM and 3.47 points above it for DiM-TS (KS 0.010 versus 0.089). For high glucose, time above 10.0 and 13.9~mmol/L had KS distances of 0.014 and 0.008 for CGM-FM, compared with 0.067 and 0.101 for DiM-TS, which underrepresented hyperglycaemic exposure.

Low glucose required a different comparison, because most windows contained no readings below 3.0~mmol/L: 74.5\% of real windows, 74.4\% of CGM-FM windows and 86.5\% of DiM-TS windows (Fig.~\ref{fig:clinical}d). We therefore compared mean low-glucose exposure as well as its distribution. Mean time below 3.0~mmol/L differed from the real reference by less than 0.01 percentage points for CGM-FM and was 0.24 points lower for DiM-TS (KS 0.010 versus 0.120). Low-glucose events began after at least 15 consecutive minutes below 3.9~mmol/L. The mean event count was lower than the real reference by 0.03 events per window for CGM-FM and 0.31 for DiM-TS. Figure~\ref{fig:clinical}e compares the distributions of the longest observed event duration.

Together, these results show that CGM-FM preserved the clinical features examined here, including the rate of glucose change and low-glucose exposure, while yielding low membership detection (Section~\ref{subsec:benchmark}). The higher detection for DiM-TS was not accompanied by closer clinical fidelity: its releases were both more detectable and further from the real distributions.

\input{sections/generated/figure_clinical}
\input{sections/generated/clinical_table}

\FloatBarrier
\subsection{Membership was detected in both atypical participants and matched controls}
\label{subsec:concentration}

Section~\ref{subsec:instrument} selected both atypical and typical participants because participants with atypical glycaemic profiles are often assumed to be the most exposed. We tested this assumption by comparing membership detections between the two groups (Fig.~\ref{fig:patients}). For DiM-TS, detections were not concentrated among atypical participants. Counts were 8/13 atypical participants versus 10/13 controls for one-day glucose, 7/13 versus 7/13 with basal insulin, and 8/13 versus 12/13 for seven-day glucose (Fig.~\ref{fig:patients}c). For CGM-FM, counts were 1, 3 and 2 atypical participants versus 0, 0 and 1 controls in the same settings.

The two groups nevertheless differed in glycaemic profile (Fig.~\ref{fig:patients}a). For six measures (mean glucose, coefficient of variation (CV), TIR, time below 3.9~mmol/L, MAG and CONGA-1), we ranked each participant's median real one-day value among all 506 eligible participants. Every atypical participant was below the 2nd or above the 98th percentile on at least one measure. Six had high mean glucose with low TIR, and seven had low mean glucose, most with high TIR and high time below 3.9~mmol/L. Controls had less extreme values. The groups also differed in source dataset. All targets came from three of the datasets pooled in the MetaboNet release: the Loop, DCLP3 and DCLP5 datasets. Ten of the 13 atypical participants came from the Loop dataset, whereas 10 of the 13 controls came from the DCLP3 dataset; controls were matched on window count but not on source dataset (Methods, Section~\ref{subsec:matching}).

A detection records only whether the member release ranked first, not how strongly it stood out. Figure~\ref{fig:patients}b therefore shows a standardized score, $z_t$: the mean distance to the 25 non-member releases minus the distance to the member release, divided by the standard deviation of the 25 non-member distances. A positive score means that the member release was closer to the participant's recordings than the average non-member release. Detection still followed the rank rule of Section~\ref{subsec:instrument}, not a $z_t$ cutoff. For DiM-TS, the score was positive in 76 of the 78 participant--setting combinations, with medians of 8.8--11.3 in atypical participants and 2.1--8.7 in controls. For CGM-FM, median scores in both groups were between $-0.2$ and 0.5.

Atypical participants thus had somewhat larger median scores under DiM-TS. To test whether the groups differed beyond the binary detection, we estimated the probability that a randomly chosen atypical participant had a larger unstandardized distance gap than a randomly chosen control; 0.5 indicates no difference (group AUC; Methods, Section~\ref{subsec:stats}). This comparison concerns the two participant groups and is distinct from the membership ROC analysis in Section~\ref{subsec:benchmark}. For DiM-TS, the probabilities were 0.54, 0.64 and 0.62 in the three settings (exploratory Mann--Whitney $P=0.72$, 0.24 and 0.33). For CGM-FM, they were 0.64, 0.50 and 0.56 ($P\geq0.24$). Larger gaps in some atypical participants therefore did not translate into more detections: detection requires only that the member release rank first, which most controls also achieved under DiM-TS.

Membership exposure under DiM-TS was therefore not limited to atypical participants, and an audit restricted to them would have missed 7--12 detections among controls in each setting. Because the groups also differed in source dataset, these results do not separate the effect of glycaemic profile from that of the source dataset. Since atypical profiles did not explain which participants were detected, we next examined which properties of the recordings the attack relied on.

\input{sections/generated/figure_patients}

\FloatBarrier
\subsection{DiM-TS membership detections depended mainly on temporal order}
\label{subsec:mechanism}

Atypical glycaemic profiles did not explain which participants were detected under DiM-TS (Section~\ref{subsec:concentration}). We therefore asked which properties of its synthetic sequences allowed the attack to match a participant to the member release. This analysis focused on DiM-TS, the strongest published comparator, which yielded 18, 14 and 20 detections among 26 targets in the three settings (Table~\ref{tab:benchmark}). CGM-FM yielded 1--3 detections, close to the single detection expected by chance among 26 targets, which leaves little signal to locate. The operations below also remove properties that realistic CGM data must keep, so they serve here as tools for locating the comparator's signal, not as modifications to be applied to CGM-FM.

We repeated the audit after changing the sequences supplied to the distance calculation. Each operation removes one candidate source of the signal while keeping the others (Table~\ref{tab:transformations}). Hourly averaging removes detail finer than one hour. Mean removal removes each window's overall glucose level, and within-window standardization additionally removes the amplitude of variation. Adjacent differences keep the changes between consecutive readings but discard the absolute level. Temporal-order removal keeps every value but discards their sequence: values are arranged in ascending order within each window and channel (Supplementary Fig.~\ref{fig:temporal}). This keeps the mean, SD, CV and time in each glucose range, but event timing and duration can change, and sorting glucose and basal insulin separately breaks their alignment. Each operation was applied to the real target windows and to every synthetic release, and the non-member distances were recalculated; the generators were not retrained (Methods, Section~\ref{subsec:transforms}).

Operations that kept temporal order left detection largely unchanged. Compared with 18, 14 and 20 detections for the original sequences, hourly averaging gave 19, 16 and 20, mean removal 18, 17 and 18, and within-window standardization 16, 12 and 18. Fine detail, overall glucose level and amplitude therefore did not account for most detections. Removing temporal order reduced detections to 8, 8 and 7; the remaining detections relied on the distribution of values, which this operation keeps. Adjacent differences, which discard the absolute level but keep the sequence of changes, gave 17, 8 and 12. Removing the order of these differences as well, which leaves only the distribution of changes, reduced detections to 0, 2 and 0. More than half of the DiM-TS detections thus depended on temporal order, with a smaller part carried by the distribution of glucose values.

\input{sections/generated/temporal_transformations_table}

Removing temporal order is not a usable remedy for this leakage. It changes the rate of glucose change, glycaemic excursions and the timing and duration of low-glucose events, which are the properties measured by MAG, GVP, CONGA-1 and the event analyses in Section~\ref{subsec:clinical}. These were also the measures on which DiM-TS departed most from the real data. CGM-FM yielded low detection with its sequences unchanged, while keeping these measures close to the real distributions. Because each operation also changes the audit itself, fewer detections after a transformation should not be read as evidence that transformed data are safe to share.

%% file: sections/generated/figure_design.tex
\begin{figure}[!htbp]
\centering
\includegraphics[width=\linewidth]{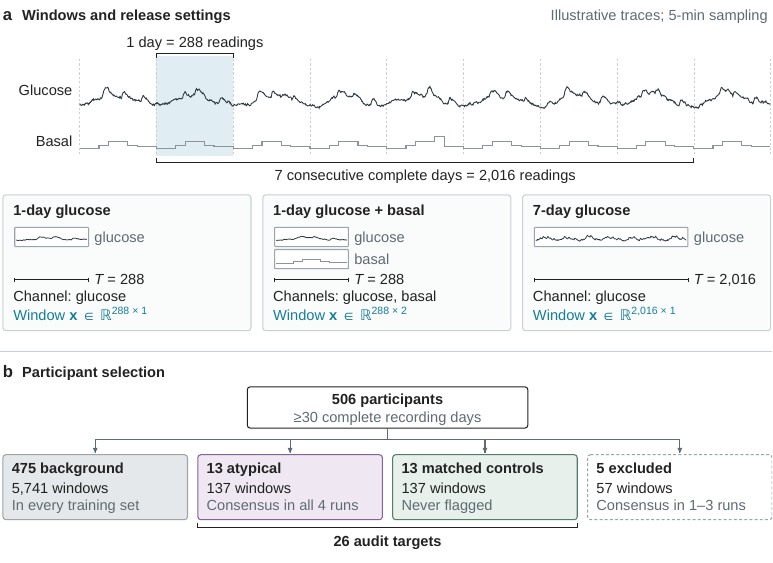}
\caption{Data windows, cohort and release configurations.
\textbf{a}, CGM recordings sampled every 5~min were cut into complete calendar-day windows without imputation. The three release configurations differ in window length $T$ and number of channels $C$: one-day glucose ($288\times1$), one-day glucose with basal insulin ($288\times2$) and seven-day glucose ($2{,}016\times1$). Generators are trained on, and release, windows of the same shape; channels are standardized separately. Each setting contains 6{,}072 real windows, 5{,}741 of them from background participants. Traces are schematic and do not show cohort data.
\textbf{b}, Participant selection and training population. Each of 13 screening methods flagged 25 participants; agreement among at least seven methods defined consensus selection. Thirteen participants met this criterion under all four random seeds. Five met it under only one to three seeds and were excluded. Each of the 13 controls was never flagged and was matched to an atypical participant on retained one-day window count. The 475 background participants were included in every training set.}
\label{fig:design}
\end{figure}

%% file: sections/generated/figure_audit.tex
\begin{figure}[!htbp]
\centering
\includegraphics[width=\linewidth]{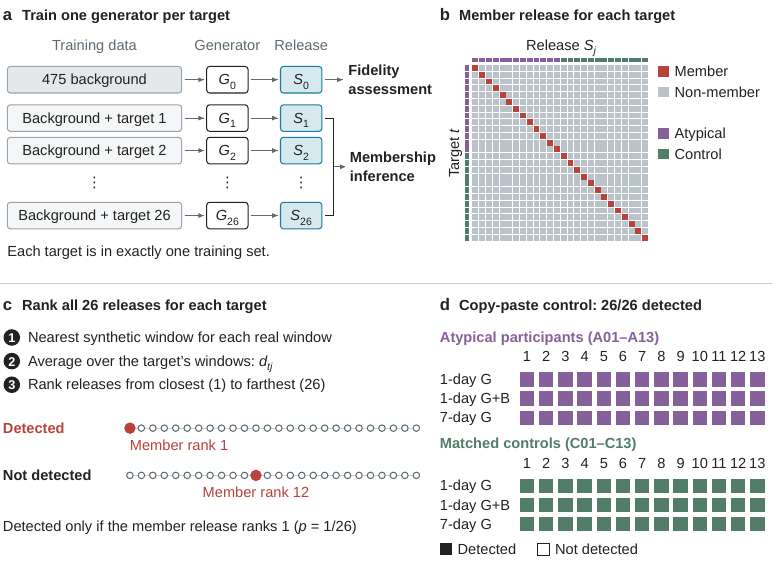}
\caption{Participant-level membership inference and the copy-paste control.
\textbf{a}, $G_0$ is trained on the 475 background participants. Each $G_j$ adds one target participant $j$ ($j=1,\dots,26$) to that population. $S_0$ is used for fidelity assessment, whereas $S_1,\dots,S_{26}$ are used for membership inference. Architecture and hyperparameters are held fixed within each generator and release setting.
\textbf{b}, Rows represent target participants and columns represent releases. A red cell means that the target's data were used for training; a grey cell means they were not. For each target, there is one member release and 25 non-member references. Purple and green strips identify atypical participants and matched controls, respectively.
\textbf{c}, All releases are subsampled to 5{,}741 windows. For each target window, we calculate its distance to the nearest synthetic window, then average over the target's windows to obtain $d_{tj}$. Distances are Euclidean on flattened windows, divided by $\sqrt{TC}$. We rank all 26 releases by this distance. Detection requires the member release to be strictly closest, corresponding to $p_t=1/26<0.05$; ties do not qualify. Example ranks illustrate the decision rule.
\textbf{d}, The copy-paste control samples training windows with replacement and releases them unchanged. Each square shows the observed membership decision for one target in one release setting. Filled squares, detected; G, glucose; B, basal insulin. A01--A13 and C01--C13 identify the atypical participants and their matched controls, as in Fig.~\ref{fig:patients}. All 26 targets were detected in each setting. Counts use the nominal per-participant threshold without correction for multiple participants.}
\label{fig:audit}
\end{figure}

%% file: sections/generated/figure_model_structure.tex
\begin{figure}[!htbp]
\centering
\includegraphics[width=\linewidth]{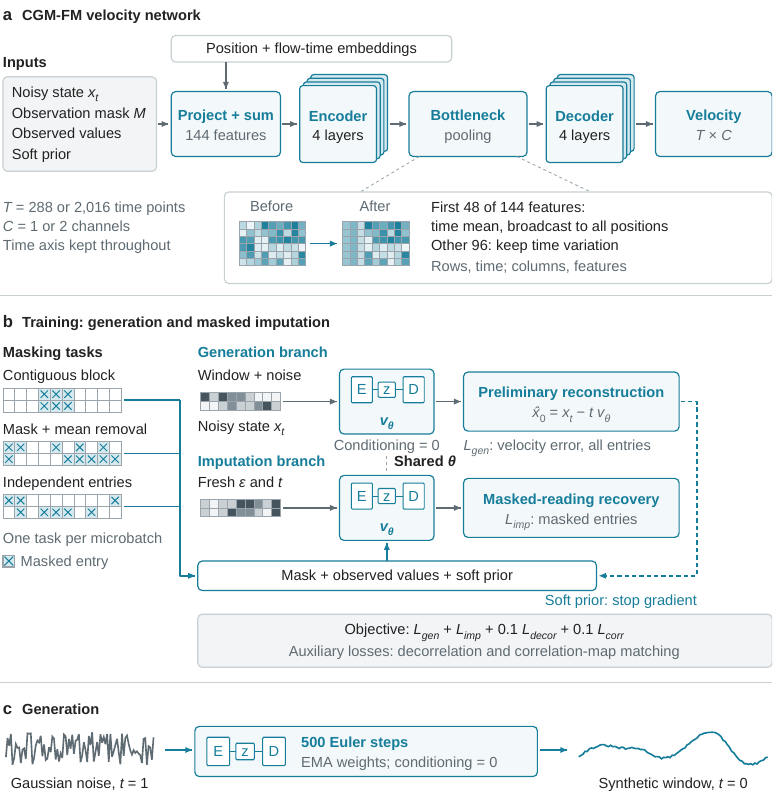}
\caption{CGM-FM architecture, training and generation.
\textbf{a}, The shared velocity network combines linear projections of the noisy state and conditioning inputs with positional and flow-time embeddings. Four Transformer encoder layers lead to a layer-normalized bottleneck. The first 48 of its 144 features are averaged over time and broadcast to all positions; the remaining 96 retain their time dependence. Four decoder layers, followed by layer normalization and a linear projection, predict the velocity. Both stacks use self-attention and preserve the time axis. The three input shapes are $288\times1$, $288\times2$ and $2{,}016\times1$.
\textbf{b}, Training uses a generation branch and an auxiliary imputation branch with shared weights $\theta$. Each branch independently samples Gaussian noise and flow time to construct $x_t=(1-t)x_0+t\epsilon$. The generation branch has zero conditioning and supplies a preliminary reconstruction. This reconstruction is detached from the gradient and used as a soft prior at masked positions in the imputation branch. One of three masking tasks is sampled per microbatch. The mean-removal task centres the observed values and soft prior using the observed-value mean. Crosses denote masked entries. Generation and imputation losses compare predicted velocities with $\epsilon-x_0$ at all entries and masked entries, respectively. Auxiliary losses act on the bottleneck before pooling. E, z and D denote the encoder, bottleneck and decoder.
\textbf{c}, Generation starts from Gaussian noise at $t=1$ and uses 500 Euler steps to reach $t=0$, with exponential-moving-average (EMA) weights and zero conditioning. Matrices and traces illustrate operations; they are not measured model outputs.}
\label{fig:model_structure}
\end{figure}

%% file: sections/generated/figure_roc.tex
\begin{figure}[!htbp]
\centering
\includegraphics[width=\linewidth]{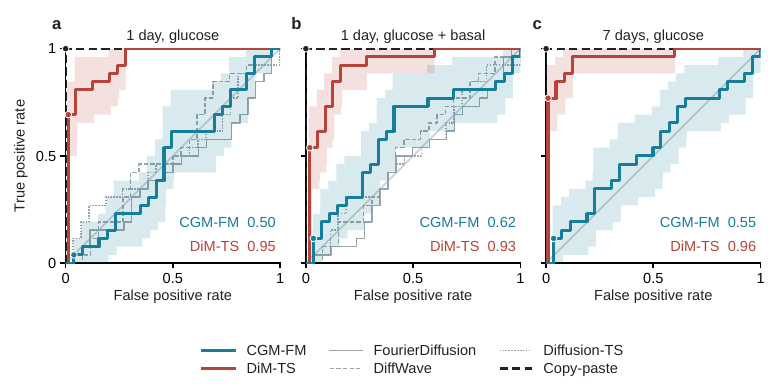}
\caption{Membership-inference receiver operating characteristic (ROC) curves across decision thresholds.
For each target, the 26 releases were ranked by distance to the target's real windows. The rank threshold was swept from 1 to 26 over 26 member and 650 non-member comparisons.
\textbf{a}, One-day glucose. \textbf{b}, One-day glucose with basal insulin. \textbf{c}, Seven-day glucose, for which three generators were evaluated.
Values in each panel are areas under the curve (AUC) for CGM-FM and DiM-TS; AUCs for all generators are given in Table~\ref{tab:benchmark}. Circles mark rank~1, the detection threshold used in Table~\ref{tab:benchmark}, for CGM-FM, DiM-TS and the copy-paste control. Shaded bands show pointwise 95\% percentile bootstrap intervals for CGM-FM and DiM-TS (10{,}000 resamples of the 26 targets, taken at each false positive rate). The thin diagonal line indicates no discrimination. The threshold applies per participant and requires all 26 releases, and all targets share these releases within one training replicate. The curves and bands therefore describe this audit, not an attacker holding a single release, and the bands do not include variation between training runs.}
\label{fig:roc}
\end{figure}

%% file: sections/generated/figure_clinical.tex
\begin{figure}[!htbp]
\centering
\includegraphics[width=\linewidth]{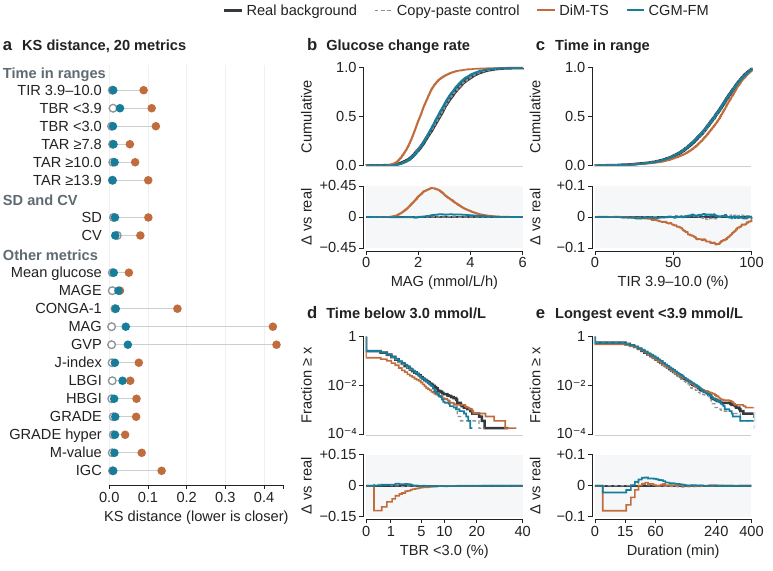}
\caption{Clinical CGM distributions in one-day glucose releases.
\textbf{a}, Kolmogorov--Smirnov (KS) distance between synthetic and real window distributions for the 20 core metrics, in the order of Table~\ref{tab:utility}: time in ranges, then SD and CV, then the remaining metrics; open circles denote the copy-paste control.
\textbf{b},\textbf{c}, Empirical cumulative distributions of mean absolute glucose change (MAG) and time in range (TIR).
\textbf{d},\textbf{e}, Fraction of windows with at least a given time below 3.0~mmol/L (\textbf{d}) or a given longest event below 3.9~mmol/L (\textbf{e}); the vertical axis is logarithmic and the horizontal axis square-root scaled. Windows without any exposure made up 74.5\%, 74.4\% and 86.5\% of real, CGM-FM and DiM-TS windows in \textbf{d}, and 43.6\%, 45.8\% and 51.6\% in \textbf{e}. Events require at least 15~min below threshold and include boundary-censored events.
The lower strip in \textbf{b}--\textbf{e} shows each synthetic curve minus the real curve on a magnified axis; in \textbf{b} and \textbf{c} its largest absolute value equals the KS distance in \textbf{a}.
Each distribution uses all 5{,}741 windows per set; real windows come from the 475 background participants and synthetic windows from each model's background release. Summaries are descriptive and window-weighted, from one release per model. Supplementary Fig.~\ref{fig:supp_ks} covers all configurations.}
\label{fig:clinical}
\end{figure}

%% file: sections/generated/clinical_table.tex
\begin{table}[p]
\caption{Clinical CGM characteristics of one-day glucose windows. Values are medians [first, third quartiles].}
\label{tab:utility}
\centering\scriptsize\renewcommand{\arraystretch}{1.16}
\begin{tabular}{@{}lrrr@{}}
\toprule
Metric & Real background & CGM-FM & DiM-TS \\
\midrule
TIR $3.9\leq G<10.0$ (\%) & 76.74 [63.89, 87.15] & 76.39 [63.19, 87.15] & 80.21 [68.06, 89.24] \\
TBR $<3.9$ (\%) & 1.39 [0.00, 4.17] & 1.39 [0.00, 4.51] & 0.69 [0.00, 3.47] \\
TBR $<3.0$ (\%) & 0.00 [0.00, 0.35] & 0.00 [0.00, 0.35] & 0.00 [0.00, 0.00] \\
TAR $\geq7.8$ (\%) & 45.49 [30.90, 60.42] & 45.49 [30.90, 60.07] & 42.71 [28.47, 57.29] \\
TAR $\geq10.0$ (\%) & 19.44 [9.03, 34.03] & 19.79 [8.68, 34.03] & 17.01 [7.64, 30.21] \\
TAR $\geq13.9$ (\%) & 1.04 [0.00, 8.33] & 0.69 [0.00, 7.99] & 0.00 [0.00, 5.90] \\
\addlinespace[3pt]
SD & 2.43 [1.90, 3.08] & 2.45 [1.89, 3.09] & 2.26 [1.83, 2.81] \\
CV \% & 30.71 [25.70, 36.38] & 30.63 [25.42, 36.35] & 29.27 [24.66, 34.72] \\
\addlinespace[3pt]
Mean glucose & 7.88 [6.98, 8.96] & 7.89 [7.02, 8.99] & 7.72 [6.91, 8.73] \\
MAGE & 4.58 [3.55, 5.85] & 4.62 [3.58, 5.93] & 4.51 [3.64, 5.68] \\
CONGA-1 & 2.27 [1.79, 2.79] & 2.25 [1.79, 2.77] & 2.00 [1.61, 2.41] \\
MAG & 2.81 [2.25, 3.39] & 2.74 [2.23, 3.29] & 2.07 [1.70, 2.45] \\
GVP \% & 40.97 [29.11, 54.40] & 39.18 [28.45, 51.78] & 25.00 [18.03, 32.85] \\
J-index & 34.85 [26.45, 46.35] & 35.09 [26.44, 46.94] & 32.53 [25.29, 42.82] \\
LBGI & 0.64 [0.25, 1.26] & 0.58 [0.22, 1.25] & 0.55 [0.21, 1.12] \\
HBGI & 4.09 [2.19, 6.98] & 4.15 [2.19, 7.08] & 3.59 [1.96, 6.14] \\
GRADE & 4.54 [2.68, 7.18] & 4.61 [2.74, 7.25] & 4.10 [2.42, 6.47] \\
GRADE hyper (\%) & 81.17 [67.82, 89.53] & 81.43 [67.89, 89.91] & 80.44 [67.32, 88.59] \\
M-value & 10.29 [5.48, 18.47] & 10.45 [5.45, 18.94] & 8.71 [4.75, 15.67] \\
IGC & 1.45 [0.84, 2.31] & 1.46 [0.85, 2.33] & 1.15 [0.70, 1.82] \\
\botrule
\end{tabular}
\par\smallskip\begin{minipage}{\linewidth}\footnotesize
Each set contains 5,741 windows; the real windows come from the 475 background participants. Range thresholds are in mmol/L. Mean glucose, SD, MAGE and CONGA-1 are in mmol/L and MAG in mmol/L/h; the remaining measures without a unit are indices. Values are pooled over windows. Full distributions, the copy--paste control, KS and Wasserstein distances and the other configurations are in the source data.
\end{minipage}
\end{table}

%% file: sections/generated/figure_patients.tex
\begin{figure}[!htbp]
\centering
\includegraphics[width=\linewidth]{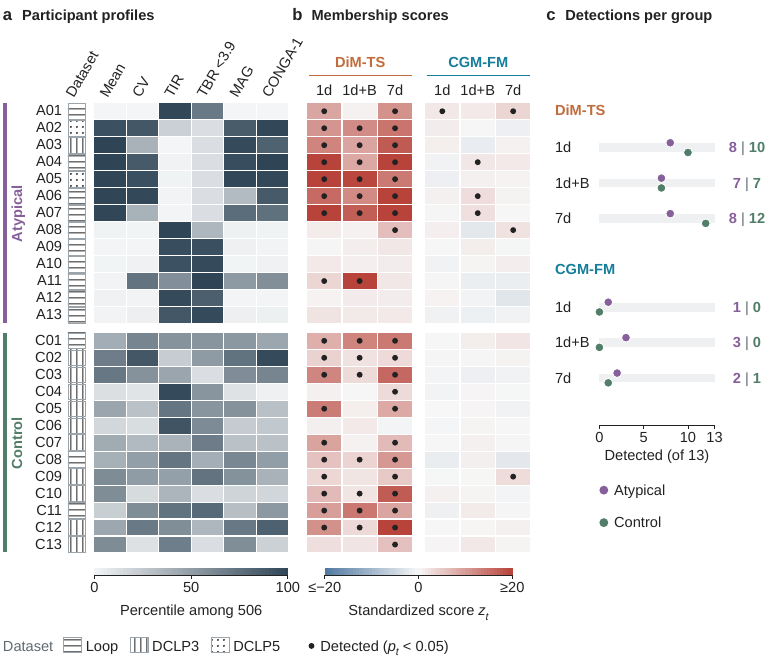}
\caption{Glucose profiles, data sources and membership detections in the same 26 participants.
\textbf{a}, Each row is one participant: A01--A13 are atypical participants and C01--C13 their matched controls; matching suffixes identify pairs. Patterned cells identify the source dataset in the MetaboNet release: horizontal lines, the Loop dataset; vertical lines, the DCLP3 dataset; dots, the DCLP5 dataset. Shaded cells show each participant's median real one-day metric as a percentile among all 506 eligible participants (475 background, 26 targets and five excluded from model training). Darker shading denotes a larger value. Measures are mean glucose; coefficient of variation (CV), glucose standard deviation relative to its mean; time in range (TIR), the percentage of readings from 3.9 to below 10.0~mmol/L; time below range (TBR), here below 3.9~mmol/L; mean absolute glucose change (MAG), the rate of glucose change; and CONGA-1, variability in one-hour glucose differences. These summaries describe the profiles, not the multi-method selection rule.
\textbf{b}, For each participant and generator, $z_t$ is the mean non-member distance minus the member distance, divided by the standard deviation of the 25 non-member distances. Positive values indicate a closer member release; colours saturate at $|z_t|=20$. Dots mark detections under the empirical rank rule ($p_t<0.05$), not a Gaussian $z$ threshold. 1d, one-day glucose; 1d+B, one-day glucose with basal insulin; 7d, seven-day glucose.
\textbf{c}, Counts of the marked detections in \textbf{b}, with 13 participants per group; numbers at right give atypical $|$ control counts, and setting abbreviations are as in \textbf{b}. The panels relate participant profiles to individual scores and group counts; detections occur in both groups. Source-dataset imbalance prevents attributing group differences to glycaemic profile alone.}
\label{fig:patients}
\end{figure}

%% file: sections/generated/temporal_transformations_table.tex
\begin{table}[!htbp]
\caption{DiM-TS membership detections after sequence transformations.}
\label{tab:transformations}
\centering\small
\setlength{\tabcolsep}{3pt}
\renewcommand{\arraystretch}{1.15}
\begin{tabular}{@{}>{\raggedright\arraybackslash}p{0.21\linewidth}>{\raggedright\arraybackslash}p{0.40\linewidth}*{3}{>{\centering\arraybackslash}p{0.10\linewidth}}@{}}
\toprule
Operation & Change within each window and channel & \multicolumn{3}{c}{Detected targets (of 26)} \\
\cmidrule(l){3-5}
& & 1-day glucose & 1-day glucose + basal & 7-day glucose \\
\midrule
Original sequence & Use the readings unchanged. & 18 & 14 & 20 \\
\addlinespace
Hourly averaging & Replace each non-overlapping block of 12 readings by its mean. & 19 & 16 & 20 \\
\addlinespace
Mean removal & Subtract the window mean from each reading. & 18 & 17 & 18 \\
\addlinespace
Within-window standardization & Subtract the window mean, then divide by its standard deviation plus $10^{-6}$. & 16 & 12 & 18 \\
\addlinespace
Adjacent differences & Replace consecutive readings by next minus current. & 17 & 8 & 12 \\
\addlinespace
Temporal-order removal & Arrange readings in ascending value order. & 8 & 8 & 7 \\
\addlinespace
Differences + order removal & Calculate adjacent differences, then arrange them in ascending value order. & 0 & 2 & 0 \\
\botrule
\end{tabular}
\par\smallskip
\begin{minipage}{\linewidth}\footnotesize
Readings are five minutes apart. Each operation was applied to the real target windows and the synthetic releases before nearest-neighbour distances and the non-member references were recalculated; generators were not retrained. Counts use the nominal per-participant threshold $p_t<0.05$. Adjacent differences are signed. Only DiM-TS was analysed (Section~\ref{subsec:mechanism}); detections for CGM-FM's unmodified releases are given in Table~\ref{tab:benchmark}.
\end{minipage}
\end{table}

%% file: sections/03_discussion.tex
\section{Discussion}\label{sec:discussion}

We evaluated synthetic CGM against two requirements that reviews of synthetic health data have identified as needing joint assessment: clinical fidelity and patient-level membership privacy~\cite{Yoon2023EHRSafe,Sella2025MIICSDG,Kaabachi2025Scoping}. CGM-FM closely reproduced the 20 clinical glycaemic metrics and yielded 1--3 membership detections among 26 targets, close to the single detection expected by chance. DiM-TS, the published comparator with the best Context-FID, yielded 14--20 detections, and its ROC AUCs were 0.93--0.96, compared with 0.50--0.62 for CGM-FM. Its higher detection was not accompanied by closer clinical agreement. In this evaluation, fidelity and membership privacy were therefore not in direct conflict: the more detectable generator was also further from the real data.

Earlier work on synthetic glucose data has used physiological simulators and data-driven generators. The UVA/Padova simulator generates virtual patients from a physiological model for testing insulin-dosing algorithms~\cite{DallaMan2014UVA}. Data-driven generators have produced personalized glucose time series~\cite{Zhu2023GluGAN} and glucose traces with differential privacy guarantees~\cite{Lamp2023GlucoSynth}. Formal guarantees of this kind bound the privacy loss of training by design~\cite{Dwork2006Calibrating}, but they do not show how exposed individual people are in a given release. Our study complements this work with an empirical, participant-level audit that compares releases from generators trained with and without each target, applied to a new generator and to four published time-series generators.

The clinical measures also show why a general fidelity score was not sufficient. DiM-TS had the best Context-FID among the published generators and approximated the amplitude of glycaemic excursions, but it underestimated the rate of glucose change, trajectory variability and low-glucose exposure. These dynamic features matter for the intended uses of synthetic CGM. Forecasting models learn from short-term glucose changes~\cite{Li2020GluNet}, and insulin-dosing algorithms are tested on the timing and duration of glycaemic excursions~\cite{DallaMan2014UVA}. Consensus recommendations likewise place time below range and glycaemic variability among the core CGM outcomes~\cite{Battelino2019TimeInRange,Battelino2023Consensus}. Evaluations of synthetic CGM should therefore include rate-of-change and event-based measures alongside measures of amplitude and time in range.

The transformation analysis indicates where DiM-TS leaked membership information. Its detections persisted after removing each window's glucose level, amplitude and sub-hourly detail, but fell from 18, 14 and 20 to 8, 8 and 7 when temporal order was removed. Its releases therefore retained trajectory shapes specific to training patients, rather than only their glucose ranges. This is consistent with evidence that generative models can reproduce individual training examples~\cite{Hilprecht2019MonteCarlo,Carlini2023Extracting}. Two implications follow. First, audits that compare only value distributions or summary statistics may underestimate leakage, because the signal lay in the sequence. Second, removing temporal order is not a remedy: it reduced detection by discarding the glucose dynamics that clinical fidelity requires, in line with the broader observation that privacy obtained by degrading synthetic data comes at a cost in utility~\cite{Stadler2022SyntheticData}. CGM-FM achieved low detection without this loss.

Studies of memorization and membership inference have often found that rare or outlying records are the most vulnerable~\cite{Feldman2020LongTail,vanBreugel2023DOMIAS,Meeus2023Achilles}, and we expected atypical glycaemic profiles to behave similarly. Under DiM-TS, however, matched controls were detected as often as atypical participants, and although atypical participants had somewhat larger membership scores, the groups were not clearly separated (group AUC 0.54--0.64). One possible explanation is that DiM-TS leakage was carried by individual trajectory shapes, which every participant has, rather than by extreme glucose values. This is also consistent with the observation that vulnerability to membership inference is relative and not confined to outliers~\cite{Carlini2022Onion}. An audit that selected only participants with unusual profiles would have missed many of the exposed participants. Because the two groups also differed in source dataset, this comparison does not show that glycaemic profile is unrelated to risk.

These results suggest four practices for sharing synthetic CGM. Membership should be audited at the individual person level, by comparing releases from generators trained with and without each target, because closeness to real data alone does not demonstrate membership. Audit targets should include patients with common as well as atypical profiles. Attacks should operate on complete sequences rather than on summary statistics. Finally, fidelity should be assessed with clinical measures of glucose dynamics, so that low detection cannot be achieved by discarding them.

Our membership inference audit used 25 reference models trained on a shared background population, each excluding the target participant and including a different participant instead.
This design provides privileged reference information that would not ordinarily be available to an external adversary, representing a favourable setting for membership inference rather than a realistic attack scenario.
CGM-FM exhibited low membership detection even under these conditions, although this does not constitute a formal privacy guarantee.
Future work should examine the generalisability of these findings across patient populations and recording durations, as well as the downstream utility of synthetic CGM.

Synthetic CGM can combine close clinical fidelity with low patient-level membership detection, but general fidelity scores alone do not reveal which generators achieve this. In our evaluation, the published generator with the best general fidelity score exposed more than half of the audited patients, including those with typical glycaemic profiles. Patient-level membership audits should therefore accompany clinical fidelity assessment before synthetic CGM data are shared.

%% file: sections/04_methods.tex
\section{Methods}\label{sec:methods}

\subsection{Data, cohort and preprocessing}\label{subsec:cohort}\label{subsec:windows}\label{subsec:sex}
Recordings were drawn from version~1.1 of the public MetaboNet release~\cite{Wolff2026MetaboNet}, downloaded in June 2026. This release contains CGM and insulin records from people with type~1 diabetes in 14 source datasets. Because the same participant identifier can occur in different datasets, we identified participants by the combination of source dataset and identifier, which gave 1{,}907 participants.

The analysis cohort was defined so that every participant could contribute to all three release settings. A complete day contained all 288 five-minute glucose readings, without interpolation. We first kept participants with at least 30 complete days (1{,}329 participants), enough to estimate each participant's own glucose distribution during profile screening. For the setting with basal insulin, participants also needed a basal-insulin record and a recorded body weight (1{,}208 participants). For the seven-day setting, they needed at least four non-overlapping windows of seven consecutive complete days, both for glucose alone and for glucose with basal insulin; in the two-channel setting, a day was complete only if both channels were complete. These criteria left 506 participants from five datasets: Loop~\cite{Lum2021Loop} ($n=305$), DCLP3~\cite{Brown2019DCLP3} ($n=98$), DCLP5~\cite{Breton2020DCLP5} ($n=77$), PEDAP~\cite{Wadwa2023PEDAP} ($n=23$) and HUPA-UCM~\cite{Hidalgo2024HUPA} ($n=3$) (Supplementary Table~S1). Participants in the other nine datasets had fewer than 30 complete days, lacked basal-insulin or body-weight records, or lacked four complete seven-day windows.

Readings were sampled every five minutes. A one-day window contained 288 readings from one complete calendar day, and a seven-day window contained 2{,}016 readings from seven consecutive complete days; windows never crossed participant boundaries. Profile screening used all 107{,}927 complete one-day glucose windows of the 506 participants. Generator training and evaluation used a common set of 6{,}072 seven-day intervals, namely those available in both seven-day settings. Seven-day windows covered these intervals and one-day windows used their first day. The three settings therefore contained the same participants, the same number of windows per participant and the same start dates, whereas seven-day windows contained seven times as many readings. The two-channel setting contained glucose and basal insulin divided by body weight in kilograms; recorded weights were converted from pounds. The model generated the two channels jointly.

Screening and matching (Section~\ref{subsec:outliers}) assigned 13 participants to the atypical group and 13 to the control group. Five participants who met the atypical consensus in only one to three of the four screening runs were excluded from training and from the target groups, but remained in the 506-participant reference used to describe participant profiles. The remaining 475 participants formed the background training population. Of the 6{,}072 windows, 5{,}741 came from the background population, 137 from each target group and 57 from the excluded participants; the last were not used for training.

Each channel was standardized using a fixed population mean $\mu_c$ and standard deviation $\sigma_c$, clipped at five standard deviations and divided by five:
\begin{equation}
 x_{ic}=\frac{1}{5}\operatorname{clip}\!\left(\frac{y_{ic}-\mu_c}{\sigma_c},-5,5\right),
\end{equation}
where $y_{ic}$ is the source value at position $i$ in channel $c$. Glucose means and standard deviations were 8.099 and 3.200~mmol/L for the one-channel settings, and 8.078 and 3.193~mmol/L for the two-channel setting. The corresponding constants for body-weight-normalized basal insulin were $1.3649\times10^{-3}$ and $1.5984\times10^{-3}$ after this body-weight division. No within-window normalization was applied. Seven-day windows inherited the one-day glucose constants.

These constants were calculated before the 506 participants were selected, from all participants meeting the 30-day criterion (1{,}329 for glucose alone and 1{,}208 for glucose with basal insulin), and were shared across all training sets, including those with and without each target. The membership audit therefore evaluated generator training under a fixed preprocessing transform that had been estimated using the broader cohort. Generated values were returned to the source scale using $\widehat y_{ic}=5\sigma_c\widehat x_{ic}+\mu_c$. Clinical glucose metrics were calculated after this inverse transformation.

\textbf{Sex and gender.} MetaboNet records self-reported gender; a biological-sex variable was not available. Among the 506 participants, 274 were female, 231 male and one non-binary. The atypical and control groups each comprised nine female and four male participants. Gender was not used for participant selection, matching, model inputs or training. With 13 participants in each target group, analyses were not stratified by gender.

\textbf{Ethics.} This study was a secondary analysis of de-identified data from the publicly available MetaboNet dataset~\cite{Wolff2026MetaboNet}. The source studies were approved by the institutional review boards or ethics committees responsible for each study, and participants, or their parents or guardians for minors, provided informed consent or assent as described in the original publications~\cite{Lum2021Loop,Brown2019DCLP3,Breton2020DCLP5,Wadwa2023PEDAP,Hidalgo2024HUPA}. No participants were recruited or contacted for this study, no identifiable information was accessed, and no attempt was made to re-identify any participant; the membership-inference audit was conducted within the analysis cohort under controlled conditions. Ethical approval was not required for this secondary analysis of publicly available, de-identified data.

\subsection{Selection of audit targets}\label{subsec:outliers}\label{subsec:matching}
\textbf{Atypical glycaemic profiles.} An atypical glycaemic profile has no single definition: a participant can differ from the cohort in glucose level, in the shape of daily trajectories or in the distribution of windows as a whole. We therefore combined 13 screening methods from four families (Table~\ref{tab:screening}): clinical summaries, trajectory shape, distribution comparisons and a learned representation. Each method gave every participant a score, with larger scores indicating a more atypical profile. Screening used the full one-day glucose records of the 506 participants, not the training windows, so screening and training characterized different amounts of each participant's data.

Each method flagged the 25 highest-scoring participants (approximately 5\% of the cohort), and a participant met the consensus criterion if a majority of methods (at least seven of 13) flagged them. Several methods drew random subsets of windows or random projections, so we repeated the whole procedure with four random seeds. The 13 participants who met the consensus criterion under all four seeds formed the atypical group. The five who met it under only one to three seeds were excluded from the targets, the control pool and the background population, because their status depended on the seed.

The clinical-summary methods used two feature profiles, each averaged across a participant's windows before multivariate scoring. The eight-feature profile comprised mean glucose, coefficient of variation (CV), updated glucose management indicator (uGMI)~\cite{Bergenstal2026uGMI}, time from 3.9 to below 10.0~mmol/L, time below 3.9 and 3.0~mmol/L, and time at or above 10.0 and 13.9~mmol/L. uGMI estimates an HbA1c-equivalent value from mean glucose. Screening was first run with the earlier GMI; replacing it with uGMI changed individual rankings of two clinical-summary methods but not the atypical group, the excluded participants or the control pool. The second profile comprised CONGA-1~\cite{McDonnell2005CONGA}, CV, the low- and high-glucose fractions of GRADE risk~\cite{Hill2007GRADE} and the glycaemia risk index (GRI)~\cite{Klonoff2023GRI}; GRADE and GRI assign greater risk to low or high glucose readings (Section~\ref{subsec:utility}). The elevated-variability method ranked participants by mean CV relative to the consensus threshold of 36\%~\cite{Danne2017CGM}.

The trajectory-shape methods compared windows directly. Two used dynamic time warping, which compares shapes while allowing local shifts in timing: three representative windows (medoids) were fitted with complexity-adjusted distances and a 12-reading alignment band, using at most 30 windows per participant and a 2{,}200-window probe set. Two measured local isolation as the distance from each window to its fifth-nearest window in a pool of up to 6{,}000 windows from other participants. The distribution-comparison methods compared each participant's set of windows with up to 4{,}000 reference windows. Maximum mean discrepancy used a Gaussian kernel whose bandwidth was the median positive pooled distance, and was calculated on raw windows, on raw windows excluding the participant's own windows from the reference, and on window embeddings. The embeddings, and the learned-representation method, used a self-supervised TS2Vec encoder~\cite{Yue2022TS2Vec} with 320-dimensional outputs.

\input{sections/generated/screening_methods}

\textbf{Control matching.} Controls were drawn from the 390 participants who were never among the 25 highest-scoring participants of any method under any seed; the other 116 participants were flagged at least once. Controls were matched to atypical participants on the number of retained one-day windows, because this number affects the membership statistic independently of membership: a participant with more windows has more chances for one of them to lie close to a synthetic window. Matching was greedy and without replacement. Atypical participants whose window counts were least common in the control pool were matched first, each to the available control with the closest window count, with ties broken by participant identifier. All 13 pairs had identical window counts (4--24 windows per participant). Total recording days still differed within pairs, so equal analysed window counts do not imply equal follow-up. Controls were not matched on glycaemic features or source dataset; the resulting imbalance in source datasets is reported in Section~\ref{subsec:concentration} and Supplementary Table~S1.

\subsection{Membership-inference audit}\label{subsec:design}\label{subsec:statistic}\label{subsec:floor}\label{subsec:transforms}
\textbf{Design.} The audit asks whether an attacker who holds real recordings from a target participant and the released synthetic data, but not the generator's parameters, can tell whether that participant was used for training. For each generator and release setting, we trained one background-only model and 26 target-including models, each on the background population plus one target. Generator settings were fixed within each setting. For a given target, the model that included that target was its member model, and the other 25 target-including models, each trained with a different target, supplied non-member references. These references show how a release from nearly identical training data would look without the target, information that an external attacker would not have; the audit therefore tests a setting favourable to detection. Both atypical participants and controls served as targets. The background-only release was used only for fidelity assessment.

Each model had its own training seed, derived deterministically from a base seed and the model's job name, so the same job used the same seed across release settings; all DiM-TS models within a setting shared one seed. Each model was trained once. Member and non-member models therefore differed in training randomness as well as in the added target, and these two sources could not be separated.

\textbf{Membership statistic.} For target $t$ with real windows $R_t$ and synthetic release $S_j$, we defined
\begin{equation}
 d_{tj}=\frac{1}{|R_t|}\sum_{r\in R_t}\min_{s\in S_j}\frac{\lVert r-s\rVert_2}{\sqrt{TC}},
\end{equation}
the mean distance from each real window to its nearest synthetic window, with windows flattened to $T\times C$ values. Each model released as many synthetic windows as it had training windows. Because a larger release lowers nearest-neighbour distances regardless of membership, every release was randomly subsampled to 5{,}741 windows before distances were calculated. Among candidate distances that combined nearest-window or mean distances to a release with the minimum, tenth percentile or mean across a target's windows, this variant was chosen on the copy-paste control and fixed before learned generators were evaluated. The membership gap was $\Delta_t=\operatorname{mean}_{j\ne t}(d_{tj})-d_{tt}$; positive values indicate that the target's windows were closer to the member release than to the average non-member release.

\textbf{Detection rule.} If a generator retains no information specific to target $t$, its member release should be exchangeable with the 25 non-member releases, all of which were trained on the same background population plus one other target. The rank of $d_{tt}$ among the 26 distances then gives a one-sided empirical value,
\begin{equation}
 p_t=\frac{1+\sum_{j\ne t}\mathbf{1}(d_{tj}\leq d_{tt})}{26},
\end{equation}
with ties counted against detection. A target was detected when $p_t<0.05$, which requires the member release to be the closest of the 26; the smallest attainable value is $1/26$. Detections were not adjusted for multiple targets. We also report the standardized score $z_t=\Delta_t/(s_{t,-t}+10^{-12})$, where $s_{t,-t}$ is the sample SD of the 25 non-member distances; it describes the size of the gap and is not used as a Gaussian test statistic. The attack requires no shadow models and trains no classifier.

\textbf{Sequence transformations.} To locate the signal used by the attack on DiM-TS releases, we repeated the audit after six transformations (Table~\ref{tab:transformations}). Each operation was applied within each window and channel, identically to the real target windows and to every release, after the releases had been subsampled; distances, non-member references and detections were then recalculated as above, without retraining any generator. Hourly averaging replaced each non-overlapping block of 12 readings by its mean. Mean removal subtracted the window mean from every reading. Within-window standardization also divided by the window SD plus $10^{-6}$, removing the absolute level and rescaling the amplitude. Adjacent differencing replaced consecutive readings $x_i,x_{i+1}$ by $x_{i+1}-x_i$, shortening a sequence of length $T$ to $T-1$. Temporal-order removal arranged the values in ascending order (Supplementary Fig.~\ref{fig:temporal}); this preserves each channel's value distribution but can change event durations and, with two channels, their alignment. The combined operation arranged the adjacent differences in ascending order, preserving the distribution of signed changes rather than of glucose values. The analysis was restricted to DiM-TS, the strongest published comparator; CGM-FM's detections in unmodified releases were already close to the number expected by chance.

\subsection{CGM-FM}\label{subsec:generators}\label{subsec:objectives}\label{subsec:modules}
\textbf{Overview.} CGM-FM (continuous glucose monitoring flow matching) generates complete CGM windows, either glucose alone or glucose with basal insulin, from Gaussian noise (Fig.~\ref{fig:model_structure}). One network is trained on two tasks with shared weights: unconditional generation by flow matching~\cite{Lipman2023FlowMatching}, and an auxiliary imputation task in which masked readings are recovered from the remaining observations, related to generative imputation of time series~\cite{Tashiro2021CSDI}. The model uses no participant identifiers, clinical summary measures, demographic variables or source-dataset labels as inputs. Generation is unconditional and requires only noise.

\textbf{Training objective.} Flow matching trains a velocity field that transports noise to data. For a normalized training window $x_0$, we sampled Gaussian noise $\epsilon\sim\mathcal{N}(0,I)$ and a flow time $t\sim\mathcal{U}(0,1)$ for each sample, with $t=0$ denoting data and $t=1$ noise. The linear path and target velocity were
\begin{equation}
 x_t=(1-t)x_0+t\epsilon,\qquad v^{*}=\epsilon-x_0.
\end{equation}
The generation branch received no conditioning inputs and minimized the mean squared error between the predicted velocity $v_\theta(x_t,t)$ and $v^{*}$ over all entries. Its preliminary reconstruction, $\widehat x_0=x_t-tv_\theta(x_t,t)$, was detached from the gradient and passed to the imputation branch. The imputation branch drew its own noise vector and flow time. Its conditioning inputs were an observation mask $M$, the observed values $M\odot x_0$ and the reconstruction at masked positions, $(1-M)\odot\widehat x_0$, which served as a soft prior; $\odot$ denotes elementwise multiplication. Its velocity loss was averaged over masked entries only. Each training step evaluated both branches with the same network weights.

\textbf{Network.} The velocity network treats each time point as one token. Linear projections of the noisy sequence and of the three conditioning inputs are summed into a 144-dimensional representation; in the generation branch and during sampling, the conditioning inputs are zero. A learned positional embedding identifies each position within the window, and a sinusoidal embedding of flow time, passed through a two-layer multilayer perceptron with a SiLU activation, is added to every token. Four encoder layers lead to a layer-normalized bottleneck, followed by four decoder layers. Both stacks use self-attention~\cite{Vaswani2017Attention} with eight heads, feedforward width 576, GELU activations, pre-layer normalization and no dropout; the decoder does not use cross-attention. A final layer normalization and linear projection give one velocity value per time point and channel. The network has approximately 2.09 million parameters in both one-day settings and 2.34 million for seven-day glucose; the difference comes from the longer positional embedding. Structured masking and bottleneck pooling, described next, add no trainable parameters.

\textbf{Structured masking.} The imputation branch used one of three masking tasks, sampled per microbatch. With probability 0.35, a contiguous block covering 15--55\% of the window was masked across all channels, with an independently chosen start for each sample. With probability 0.25, entries were masked independently at a rate drawn uniformly from 30--80\%, and the mean of the observed values was subtracted, separately for each sample and channel, from the observed values and the soft prior; this removed the absolute level from the conditioning inputs but not from the noisy state $x_t$. With probability 0.40, entries were masked independently at a rate drawn uniformly from 10--30\% (probability $4/9$) or 30--80\% (otherwise). Masking was used only during training.

\textbf{Bottleneck pooling and auxiliary losses.} Before decoding, the first 48 of the 144 bottleneck features were averaged over time and broadcast back to every position, giving time-invariant features; the remaining 96 retained their time dependence. Pooling operated in both training branches and during generation. Two auxiliary losses acted on the bottleneck before pooling, with each feature centred and scaled over time. For the decorrelation loss, the 144 features were divided into three groups of 48, and squared correlations between features in different groups were penalized; the grouping did not impose separate constraints on the second and third groups. The correlation-map loss was the mean squared difference between two matrices of correlations between input channels and bottleneck features, one calculated with the real window and the other with its imputation-branch reconstruction. The total objective was
\begin{equation}
 \mathcal{L}=\mathcal{L}_{\mathrm{gen}}+\mathcal{L}_{\mathrm{imp}}
 +0.1\mathcal{L}_{\mathrm{decor}}+0.1\mathcal{L}_{\mathrm{corr}},
\end{equation}
with all weights fixed throughout training.

\subsection{Training and generation}\label{subsec:training}\label{subsec:comparators}
All generators were trained through a common interface on the same normalized windows (Section~\ref{subsec:cohort}), and each model released as many synthetic windows as it had training windows. Models were trained on one NVIDIA A100-SXM4-40GB GPU each, in full 32-bit precision, and the checkpoint at the end of each assigned training budget was evaluated.

\textbf{CGM-FM.} We used AdamW with a constant learning rate of $5\times10^{-4}$, weight decay $10^{-4}$ and gradient clipping at a global norm of one. Windows were sampled uniformly with replacement. The effective batch size was 256: one-day runs accumulated eight microbatches of 32 windows, and seven-day runs accumulated 32 microbatches of eight. An exponential moving average (EMA) of the weights, with decay 0.999, was updated after every optimizer step and used for generation. One-day runs used 25{,}000 optimizer steps. Seven-day runs used 12{,}000 steps, chosen to reduce computational cost after inspecting the Context-FID learning curve of the seven-day background model; this was a quality-informed budget choice, not selection on a held-out participant set. Structured masking and bottleneck pooling used fixed settings without a hyperparameter search. Neither these settings nor the seven-day budget were chosen using membership detections.

Generation started from independent standard Gaussian noise and integrated the learned velocity field from $t=1$ to $t=0$ with 500 fixed Euler steps, using the EMA weights and zero conditioning inputs. Samples were drawn in batches of 64 without output clipping, rounding or other correction. Sampling continued the random-number stream from the end of training, with one exception. Seven-day target-including runs that resumed training restored the model, EMA, optimizer and random-number states, but the seven-day background release came from the 12{,}000-step checkpoint of a longer run that had resumed at step 10{,}000 without restoring its random-number state, and it was sampled with a reset seed. The seven-day Context-FID of 0.126 describes this background release; the membership audit used only target-including releases and was not affected. Median training time was approximately 4.4 hours per one-day model and 49.8 hours per seven-day target-including model, including resumed training, and generation took approximately 0.23 and 5.4 hours per model, respectively.

\textbf{Comparator generators.} We evaluated implementations of DiM-TS~\cite{Yao2025DiMTS}, FourierDiffusion~\cite{Crabbe2024FourierDiffusion}, DiffWave~\cite{Kong2021DiffWave} and Diffusion-TS~\cite{Yuan2024DiffusionTS}, all diffusion-based generators~\cite{Ho2020DDPM}, in both one-day settings. DiM-TS had the best one-day Context-FID among them and was the only comparator also trained in the seven-day setting; the other three had poorer one-day generation quality. Comparator settings were used without model-specific tuning. The copy-paste positive control sampled training windows unchanged, with replacement, in all settings.

Table~\ref{tab:generators} lists the architecture, training and sampling settings of every generator. Three comparator-specific settings are not shown there. DiM-TS used a cross-channel loss weight of zero for glucose alone and $8\times10^{-4}$ with basal insulin. FourierDiffusion was evaluated in its time-domain configuration, with both the Fourier transform and frequency-dependent noise scaling disabled; it also standardized each time position and channel and inverted that transform after generation. Diffusion-TS used the implementation's combined absolute-error and Fourier losses.

\input{sections/generated/generator_settings_table}

\textbf{Training exposure.} Model capacity and training exposure were not matched across generators (Table~\ref{tab:generators}). One-day CGM-FM, DiffWave and Diffusion-TS each processed approximately 6.4 million window presentations; DiM-TS processed 12.8 million because of gradient accumulation, and seven-day CGM-FM approximately 3.1 million. The comparisons therefore concern the specified implementations and checkpoints, not performance under equal capacity, compute or optimized checkpoint selection.

\subsection{Fidelity evaluation}\label{subsec:fidelity}\label{subsec:utility}
Fidelity was assessed on the background-only release of each generator, with the 5{,}741 real windows of the 475 background participants as the reference, by one general measure and a battery of clinical glycaemic metrics.

\textbf{Context-FID.} Context-FID~\cite{Jeha2022PSAGAN} compares real and synthetic windows in a learned representation. A TS2Vec encoder~\cite{Yue2022TS2Vec} was trained on the real background windows, real and synthetic windows were embedded as full-series representations, and the Fr\'echet distance between the two embedded distributions was calculated; lower values indicate greater similarity. Scoring used subsamples of 2{,}000 windows with a fixed seed. No held-out participant set was used for this measure. Repeated scoring can vary modestly across compute jobs with nominally identical inputs and seeds, so all generators within a setting were scored together in one job.

\textbf{Clinical glycaemic metrics.} We used a fixed core battery of 20 metrics drawn from established CGM measures, including those compared by Moscard\'{o} et al.~\cite{Moscardo2020Metrics}, grouped into four domains. Glucose variability comprised MAG~\cite{Hermanides2010MAG}, GVP~\cite{Peyser2018GVP}, CONGA-1~\cite{McDonnell2005CONGA}, SD, MAGE~\cite{Service1970MAGE}, CV and the J-index~\cite{Wojcicki1995Jindex}. Low glucose comprised time below 3.0 and 3.9~mmol/L and LBGI~\cite{Kovatchev1997Symmetrization}. High glucose comprised time at or above 13.9, 10.0 and 7.8~mmol/L, the hyperglycaemic fraction of GRADE risk and HBGI~\cite{Kovatchev1997Symmetrization}. Overall control comprised mean glucose, time in range (TIR), GRADE~\cite{Hill2007GRADE}, the M-value~\cite{Schlichtkrull1965Mvalue} and IGC~\cite{Rodbard2009IGC}. The core battery was the fixed output list of the metric implementation, not a selection based on observed model fit; event, position-based and hourly summaries were derived separately and are not part of it. Operational definitions are given in Table~\ref{tab:metricdefinitions}. MODD and ADRR were also computed for seven-day windows, giving 22 core outputs in that setting, and 13 additional measures were retained separately, giving 33 and 35 battery outputs for one- and seven-day windows.

All glucose values and thresholds are reported in mmol/L; device readings were divided by 18.0182, and thresholds are given at the consensus values to one decimal place. MAG is the sum of absolute differences between adjacent readings divided by elapsed hours, in mmol/L/h. MAGE is the mean amplitude of excursions between adjacent turning points that exceed one within-window SD, counting rises and falls; it depends on the implementation and is distinct from MAG. CV is 100 times SD divided by mean glucose. TIR was implemented as $3.9\leq G<10.0$~mmol/L; high-glucose proportions include values equal to their threshold, and low-glucose proportions use strict inequalities. These boundaries are stated explicitly because they may differ from some consensus definitions~\cite{Battelino2019TimeInRange,Battelino2023Consensus}.

Low-glucose events started after at least three consecutive five-minute readings below 3.9 or 3.0~mmol/L and ended after three consecutive readings at or above the same threshold; brief recoveries were included in the event. Duration extended from the first to the last below-threshold reading, including the five-minute sampling interval. Events touching a window boundary were retained, flagged as censored and limited to the observed window. Counts for the two nested thresholds were not summed. These glucose-defined events were not clinically adjudicated, and the threshold-specific recovery rule differs from consensus definitions that use a common recovery threshold~\cite{Danne2017CGM}. Clock-based metrics were not interpreted clinically because source timezones were not verified.

Each metric was summarized by window-level medians and quartiles, with means stated explicitly for low-glucose exposure and event counts. Agreement between real and synthetic distributions was described by the Kolmogorov--Smirnov (KS) distance, the largest difference between the two cumulative distributions, and by the Wasserstein distance, the area between them, which is expressed in the metric's own units. Windows with zero values were retained. These summaries describe windows rather than long-term glucose control in individuals, and the number of windows was not used for participant-level inference. Joint-phenotype plots show all observations, with lines joining medians of equal-frequency bins within each set. As a sensitivity analysis, KS distances were also calculated against all 506 participants (6{,}072 windows), including the targets and excluded participants that the background generators did not see (Supplementary Table~S2).

\input{sections/generated/metric_definitions}

\subsection{Statistics and reproducibility}\label{subsec:roc}\label{subsec:stats}
The unit of analysis was the target participant ($n=26$ per setting; 13 atypical participants and 13 controls). All models were trained once, and the 26 targets in a setting shared the same set of releases, so per-target results are not independent and no uncertainty across training replicates could be estimated. Intervals and $P$ values below are therefore descriptive. We used a nominal $\alpha$ of 0.05 throughout, and exact $P$ values are reported except where they fall below the resolution of the simulation. No test assumed normally distributed data. Analyses can be reproduced from the released code, model checkpoints and source data (Data availability; Code availability).

\textbf{Receiver operating characteristic analysis.} For each target, we ranked the 26 target-including releases by $d_{tj}$, with rank 1 the closest and ties counted against detection. Let $r_t$ be the rank of the target's member release. At threshold $m$, the $m$ closest releases for each target were called members, giving 26 member and $26\times25=650$ non-member comparisons:
\begin{equation}
\mathrm{TPR}(m)=\frac{1}{26}\sum_t\mathbf{1}(r_t\leq m),\qquad
\mathrm{FPR}(m)=\frac{\sum_t\left[m-\mathbf{1}(r_t\leq m)\right]}{650}.
\end{equation}
The AUC was $\operatorname{mean}_t\left[(26-r_t)/25\right]$, and $m=1$ corresponds to the detection criterion $p_t<0.05$. Ninety-five per cent intervals were percentile bootstrap intervals from 10{,}000 resamples of targets. The same resamples gave pointwise 95\% bands for the ROC curves of CGM-FM and DiM-TS: each resampled curve was read at fixed FPR values from 0 to 1 in steps of 0.0025, and the 2.5th and 97.5th percentiles of TPR were taken at each value. Curves were aligned by FPR rather than by threshold because FPR changes with TPR at a fixed threshold. One-sided nominal $P$ values compared each AUC with 10{,}000 simulations of independent, uniformly random ranks and were not adjusted across the 15 curves; values are given in Table~\ref{tab:benchmark}. Because the threshold was applied within each target, every target had exactly $m$ releases called members, and FPR was determined by TPR at each threshold; at $m=1$, $\mathrm{FPR}=(1-\mathrm{TPR})/25$. We therefore did not report TPR at a preselected low FPR.

\textbf{DiM-TS training checkpoints.} To examine how DiM-TS fidelity and membership signal changed with training length, we regenerated the background release and the 26 target-including releases from checkpoints at 20{,}000, 30{,}000, 40{,}000, 60{,}000, 80{,}000 and 100{,}000 optimizer steps of the runs in Table~\ref{tab:benchmark}, using 500 denoising steps, without further training. Context-FID was calculated for each background release as described above. For each target $t$ and each of its real windows $i$, we calculated the nearest-neighbour distances $d^{\mathrm{in}}_{ti}$ to the target-including release and $d^{\mathrm{out}}_{ti}$ to the background release from the same checkpoint. The per-participant membership AUC was the Mann--Whitney estimate of $P(d^{\mathrm{out}}_{ti}>d^{\mathrm{in}}_{tj})$ over all pairs of the target's windows $i,j$, with ties counted as one-half; 0.5 indicates no signal. The 26-release rank statistic was not calculated for the checkpoints. Target-including CGM-FM models were trained only at the final budget, so this analysis was restricted to DiM-TS (Supplementary Fig.~\ref{fig:dimts_steps}).

\textbf{Participant profiles and group comparisons.} For the participant-profile display (Fig.~\ref{fig:patients}a), we calculated each metric's median across a participant's real one-day windows and ranked it among all 506 eligible participants, including the five excluded from training, using the average rank for ties divided by 506 and multiplied by 100. This descriptive reference differs from the 475-participant reference used for fidelity evaluation. To compare atypical participants with controls beyond the binary detection, we calculated the group AUC from the unstandardized gaps $\Delta_t$ as the Mann--Whitney $U$ statistic divided by $13\times13$, with atypical participants as the positive group and ties contributing one-half. It estimates the probability that an atypical participant has a larger gap than a control and does not measure discrimination between members and non-members. The Mann--Whitney test was chosen because it is rank-based and makes no distributional assumption for 13 observations per group. Its two-sided $P$ values were treated as exploratory; they do not establish equivalence between groups or a population-level difference.

%% file: sections/generated/screening_methods.tex
\begingroup\small
\begin{longtable}{@{}p{0.25\linewidth}p{\dimexpr0.75\linewidth-2\tabcolsep\relax}@{}}
\caption{The 13 methods contributing to atypical-profile consensus selection.}\label{tab:screening}\\
\toprule Method & Input and participant score \\\midrule\endfirsthead
\toprule Method & Input and participant score \\\midrule\endhead
\multicolumn{2}{@{}l}{\textit{Clinical summaries}} \\
Clinical distance & Robust Mahalanobis distance of the eight-feature clinical profile from the cohort centre, accounting for feature covariance. \\
Elevated variability & Participant mean window CV minus 36 percentage points, the consensus threshold for unstable glucose~\cite{Danne2017CGM}. This supplied a ranking, rather than a stand-alone diagnostic threshold. \\
Glucose-risk distance & Robust Mahalanobis distance on CONGA-1, low- and high-glucose GRADE fractions, CV and GRI. \\
Clinical isolation & Isolation Forest anomaly score on the eight-feature profile, using 400 trees. \\
\multicolumn{2}{@{}l}{\textit{Trajectory shape}} \\
Distance to typical shapes & Mean distance from the participant's windows to their closest of three cohort medoids, using complexity-invariant dynamic time warping. \\
Shape-mixture difference & Euclidean distance between the participant's proportions assigned to the three medoids and the cohort mean proportions. \\
Mean local isolation & Mean fifth-nearest-window distance, excluding the participant's own windows from the reference pool. \\
Maximum local isolation & Maximum of those fifth-nearest-window distances across the participant's windows. \\
\multicolumn{2}{@{}l}{\textit{Distribution comparisons}} \\
Raw distribution difference & Squared maximum mean discrepancy between the participant's glucose windows and the pooled reference windows. \\
Distribution difference without self-reference & Raw-window squared maximum mean discrepancy after excluding the participant's own windows from the reference. \\
Projected distribution difference & Mean squared quantile differences over 200 random one-dimensional projections, using 256 quantiles per projection. This is a squared sliced-Wasserstein measure. \\
Embedded distribution difference & Squared maximum mean discrepancy calculated on 320-dimensional TS2Vec window embeddings. \\
\multicolumn{2}{@{}l}{\textit{Learned representation}} \\
Embedding isolation & Local Outlier Factor with 20 neighbours on participant mean TS2Vec embeddings, measuring isolation relative to nearby participants. \\
\bottomrule
\end{longtable}
\endgroup

%% file: sections/generated/generator_settings_table.tex
\begin{table}[!htbp]
\caption{Architecture, training and sampling settings of the evaluated generators.}
\label{tab:generators}
\centering\footnotesize
\setlength{\tabcolsep}{3pt}
\renewcommand{\arraystretch}{1.15}
\begin{tabular}{@{}>{\raggedright\arraybackslash}p{0.13\linewidth}*{5}{>{\raggedright\arraybackslash}p{0.164\linewidth}}@{}}
\toprule
 & CGM-FM & DiM-TS & FourierDiffusion & DiffWave & Diffusion-TS \\
\midrule
Network & Transformer encoder--decoder; width 144; 4 + 4 layers; 8 heads & Width 256; 1 encoder and 3 decoder layers; 4 heads; state dimension 1 & Width 36; 5 layers; 6 heads & WaveNet-style; 12 residual layers; widths 128; dilation cycle 6 & Width 32; 1 encoder and 1 decoder layer; 4 heads \\
\addlinespace
Parameters & 2.09\,M (2.34\,M, 7-day) & 10.51\,M (12.28\,M, 7-day) & 0.79\,M & 2.72\,M & 0.22\,M \\
\addlinespace
Optimizer and learning rate & AdamW; constant $5\times10^{-4}$; weight decay $10^{-4}$ & Adam $(0.9,0.96)$; constant $10^{-4}$ & AdamW; peak $10^{-3}$; 10\% warm-up, cosine decay & Adam; constant $2\times10^{-4}$ & Adam $(0.9,0.96)$; warm-up to $8\times10^{-4}$, halved after 3{,}000 steps without improvement, minimum $10^{-5}$ \\
\addlinespace
Training length & 25{,}000 steps (12{,}000, 7-day) & 100{,}000 steps & 1{,}115 epochs & 100{,}000 steps & 100{,}000 steps \\
\addlinespace
Batch size & 256 (accumulated) & 64, accumulated over 2 & 64 & 64 & 64 \\
\addlinespace
Window presentations & 6.4\,M (3.1\,M, 7-day) & 12.8\,M & 6.4\,M\textsuperscript{a} & 6.4\,M & 6.4\,M \\
\addlinespace
Gradient clipping & Norm 1 & Norm 1 & Norm 1 & None & Norm 1 \\
\addlinespace
EMA of weights & 0.999, every step & 0.995, every 10 steps & None & None & 0.995, every 10 steps \\
\addlinespace
Sampling & 500 Euler steps of the flow & 500 steps, cosine schedule & 1{,}000 Euler--Maruyama steps, reverse variance-preserving process & 200 ancestral steps, linear schedule $10^{-4}$--0.02 & 500 ancestral steps, cosine schedule \\
\addlinespace
Output clipping & None & Predicted clean sample to $[-1,1]$ & None & None & Predicted clean sample to $[-1,1]$ \\
\botrule
\end{tabular}
\par\smallskip
\begin{minipage}{\linewidth}\footnotesize
Parameter counts refer to the one-day glucose setting unless stated otherwise. All generators used full 32-bit precision and were evaluated at the end of their assigned training budget. EMA, exponential moving average; M, million. \textsuperscript{a}Reported for the background run.
\end{minipage}
\end{table}

%% file: sections/generated/metric_definitions.tex
\begingroup\small
\setlength{\tabcolsep}{5pt}
\renewcommand{\arraystretch}{1.15}
\newcommand{\metricgroup}[1]{\rowcolor{black!7}[0pt][0pt]\multicolumn{3}{@{}l@{}}{\strut\hspace{5pt}\textbf{#1}}\\*\midrule}
\begin{table}[!htbp]
\caption[Core clinical metrics, grouped by clinical interpretation.]{Core clinical metrics, grouped by clinical interpretation. $G$ is an individual glucose reading; $\mu$ and SD are calculated within the same window. TIR, TBR and TAR are time in, below and above range; time percentages count all readings in the interval, whether or not a hypoglycaemic episode qualifies. ``Index'' marks a score without a physical unit.}\label{tab:metricdefinitions}
\centering
\begin{tabular}{@{}>{\raggedright\arraybackslash}p{0.20\linewidth}>{\raggedright\arraybackslash}p{\dimexpr0.64\linewidth-4\tabcolsep\relax}>{\raggedright\arraybackslash}p{0.16\linewidth}@{}}
\toprule
\textbf{Metric} & \textbf{Definition} & \textbf{Unit} \\
\midrule
\metricgroup{Glucose level and time in ranges}
Mean glucose & Within-window mean glucose, $\mu$. & mmol/L \\
\addlinespace[2pt]
TIR 3.9--10.0 & Readings with $3.9\leq G<10.0$ mmol/L. & \% \\
\addlinespace[2pt]
TBR $<3.0$ & Readings with $G<3.0$ mmol/L. & \% \\
\addlinespace[2pt]
TBR $<3.9$ & Readings with $G<3.9$ mmol/L. & \% \\
\addlinespace[2pt]
TAR $\geq7.8$ & Readings with $G\geq7.8$ mmol/L. & \% \\
\addlinespace[2pt]
TAR $\geq10.0$ & Readings with $G\geq10.0$ mmol/L. & \% \\
\addlinespace[2pt]
TAR $\geq13.9$ & Readings with $G\geq13.9$ mmol/L. & \% \\
\midrule
\metricgroup{Glucose variability}
SD & Within-window sample standard deviation. & mmol/L \\
\addlinespace[2pt]
CV & $100\times SD/\mu$. & \% \\
\addlinespace[2pt]
MAG & Absolute adjacent changes per elapsed hour.\textsuperscript{a} & mmol/L/h \\
\addlinespace[2pt]
GVP & Excess trajectory length relative to a flat trace.\textsuperscript{a} & \% \\
\addlinespace[2pt]
CONGA-1 & Sample SD of one-hour glucose differences. & mmol/L \\
\addlinespace[2pt]
MAGE & Mean amplitude of qualifying glucose excursions.\textsuperscript{b} & mmol/L \\
\midrule
\metricgroup{Glucose risk indices}
J-index & $0.3247(\mu+SD)^2$. & Index \\
\addlinespace[2pt]
LBGI & Mean low-side transformed glucose risk.\textsuperscript{c} & Index \\
\addlinespace[2pt]
HBGI & Mean high-side transformed glucose risk.\textsuperscript{c} & Index \\
\addlinespace[2pt]
M-value & Mean of $|10\log_{10}(G/5.550)|^3$. & Index \\
\addlinespace[2pt]
IGC & Sum of high and low glucose indices.\textsuperscript{d} & Index \\
\addlinespace[2pt]
GRADE & Median transformed glucose risk.\textsuperscript{e} & Index \\
\addlinespace[2pt]
GRADE hyper & Share of total GRADE risk at $G>7.8$ mmol/L. & \% \\
\bottomrule
\end{tabular}
\par\smallskip
\begin{minipage}{\linewidth}\footnotesize

\noindent\textsuperscript{a}MAG (mean absolute glucose change rate) sums absolute adjacent differences and divides by elapsed hours. GVP (glucose variability percentage) calculates percentage excess path length with five-minute time spacing and glucose differences multiplied by 18.0182, as in the original definition.
\textsuperscript{b}MAGE (mean amplitude of glycaemic excursions) uses adjacent raw turning-point excursions exceeding one sample SD, including rises and falls.

\noindent\textsuperscript{c}LBGI and HBGI (low and high blood glucose indices) use the Kovatchev risk transformation after clipping glucose to 1.1--33.3 mmol/L.
\textsuperscript{d}IGC (index of glycaemic control) uses high and low thresholds of 7.8 and 4.4 mmol/L, exponents 1.1 and 2, and divisor 30, applied to glucose differences multiplied by 18.0182 as in the original definition.
\textsuperscript{e}GRADE converts glucose to mmol/L and clips transformed risk to 0--50. Its hyperglycaemic fraction is a share of risk, not a time percentage.

\end{minipage}
\end{table}

The 13 additional metrics were uGMI, median glucose, the lability index, average absolute rate of change (AARC), CONGA-2, CONGA-4, an approximate personal glycaemic state (PGS) score, GRI, blood glucose risk index (BGRI), time in 3.9--7.8, 3.9--8.9 and 2.8--7.8~mmol/L, and the hypoglycaemic GRADE fraction.

uGMI was $\left[0.07808/\mu+0.003889\right]^{-1}-23.497$~mmol/mol with mean glucose $\mu$ in mmol/L~\cite{Bergenstal2026uGMI}, converted to per cent as mmol/mol$/10.929+2.15$. CONGA-2 and CONGA-4 used two- and four-hour differences. BGRI summed LBGI and HBGI. GRI combined percentages below 3.0, from 3.0 to below 3.9, at or above 13.9, and from 10.0 to below 13.9~mmol/L with weights 3.0, 2.4, 1.6 and 0.8, respectively, and was clipped to 0--100. The hypoglycaemic GRADE fraction was the percentage of total GRADE risk below 3.9~mmol/L.

AARC, in mmol/L/min, equals $\mathrm{MAG}/60$. The lability index was the mean squared one-hour glucose difference. The approximate PGS combined transformed mean glucose, GVP and TIR terms and omitted the event-count component of the published score. 

uGMI from one- and seven-day windows summarises mean glucose and is not an estimate of HbA1c. Mean of daily differences (MODD) is the mean absolute difference between observations 24 hours apart; average daily risk range (ADRR) is the mean over days of the maximum low-side plus maximum high-side glucose-risk score.

\endgroup

%% file: sections/05_backmatter.tex
\backmatter

\bmhead{Data availability}
The real CGM and insulin data analysed in this study are available from version~1.1 of the MetaboNet dataset~\cite{Wolff2026MetaboNet} (\url{https://metabo-net.org/}), which harmonizes the publicly available Loop, DCLP3, DCLP5, PEDAP and HUPA-UCM datasets used here; access requires registration on the MetaboNet website, and use is subject to the terms of the original data providers. The trained CGM-FM background generators for the three release settings (one-day glucose, one-day glucose with basal insulin, and seven-day glucose), trained on the 475 background participants, are available on Hugging Face at \url{https://huggingface.co/lcheng2/CGM-FM} under a CC BY-NC 4.0 licence. The synthetic releases used for fidelity evaluation can be regenerated from these checkpoints with the released code. Source data for all figures and tables are provided with this paper; they contain per-window glycaemic metrics, participant-level audit ranks and summary statistics, and the per-window nearest-neighbour distances for the DiM-TS checkpoint analysis, with participants identified by anonymized identifiers. The target-including generators, the comparator generators and their synthetic releases can be trained and generated from the public MetaboNet data with the released code and training configurations.

\bmhead{Code availability}
The code used to generate the results presented in this study is publicly
available at \url{https://github.com/Cranooooooo/Metabonet_CGM_MIA} (release \texttt{npjdm-submission-v1}) under the PolyForm Noncommercial License 1.0.0.

\bmhead{Acknowledgements}
We thank the MetaboNet team and the investigators and participants of the Loop, DCLP3, DCLP5, PEDAP and HUPA-UCM studies. The source of the Loop, DCLP3, DCLP5 and PEDAP data is the Jaeb Center for Health Research, but the analyses, content and conclusions presented herein are solely the responsibility of the authors and have not been reviewed or approved by the Jaeb Center for Health Research. This work was supported by the National Research Foundation, Prime Minister's Office, Singapore, under its Campus for Research Excellence and Technological Enterprise (CREATE) -- IN-CYPHER Programme. The funder played no role in study design, data collection, analysis and interpretation of data, or the writing of this manuscript.

\bmhead{Author contributions}
L.C. conceived the study, designed and implemented CGM-FM and the membership-inference audit, performed the experiments and analyses, prepared the figures and wrote the original draft. K.W. performed experiments, including generator training and audit runs. A.R.B. and N.O. provided clinical expertise, advised on the selection and interpretation of glycaemic metrics and contributed to the clinical analysis. Y.S. and V.M. advised on privacy threat models and on the design and interpretation of the membership-inference evaluation. V.S. guided the research direction and oversaw the experimental design and the soundness of the analyses. A.A.B. supervised the research programme, acquired funding, provided resources and computing infrastructure, and contributed to the interpretation of the results. All authors reviewed and edited the manuscript and read and approved the final version.

\bmhead{Competing interests}
All authors declare no financial or non-financial competing interests.

\bmhead{Supplementary information}
The Supplementary Information file provides the source-dataset composition of the cohort, clinical fidelity across all configurations, joint CGM phenotypes, a schematic of temporal-order removal and the sensitivity of clinical fidelity to the real reference population. Metric definitions are provided in Methods. Machine-readable source data accompany the figures.

%% file: sections/06_supplementary.tex
\begingroup
\setcounter{figure}{0}
\setcounter{table}{0}
\renewcommand{\thefigure}{S\arabic{figure}}
\renewcommand{\thetable}{S\arabic{table}}
\renewcommand{\theHfigure}{supp.\arabic{figure}}
\renewcommand{\theHtable}{supp.\arabic{table}}
\begin{center}\Large\textbf{Supplementary Information}\\[6pt]
\normalsize Privacy risks and glycaemic fidelity of synthetic continuous glucose monitoring data
\end{center}

\section*{Source-dataset composition}
\begin{table}[ht]
\centering\small
\caption{Source-dataset composition of the target and background populations. Controls were not matched on source dataset (Methods).}
\begin{tabular}{lrrrr}\toprule
Dataset & Atypical & Control & Background & Excluded \\\midrule

Loop & 10 & 3 & 290 & 2 \\
DCLP3 & 1 & 10 & 86 & 1 \\
DCLP5 & 2 & 0 & 73 & 2 \\
HUPA-UCM & 0 & 0 & 3 & 0 \\
PEDAP & 0 & 0 & 23 & 0 \\
\midrule Total & 13 & 13 & 475 & 5 \\\bottomrule\end{tabular}
\end{table}
\clearpage
\begin{figure}[p]\centering
\includegraphics[width=\linewidth]{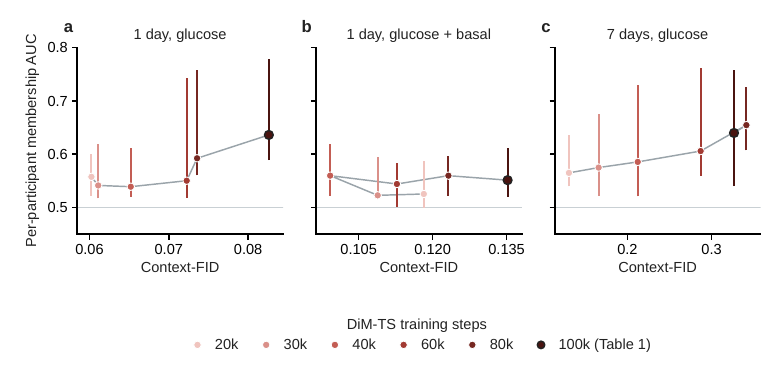}
\caption{DiM-TS fidelity and per-participant membership signal across training checkpoints. One-day glucose (a), one-day glucose with basal insulin (b) and seven-day glucose (c). Each point is one checkpoint of the DiM-TS runs in Table~\ref{tab:benchmark}, from 20{,}000 to 100{,}000 optimizer steps (shade); grey lines join checkpoints in training order. The background release and all 26 target-including releases were regenerated from the same checkpoint with 500 denoising steps, so the 100{,}000-step point uses the Table~\ref{tab:benchmark} weights but a new set of samples, and its Context-FID differs from the table (0.083, 0.135 and 0.327 versus 0.095, 0.158 and 0.330). Each checkpoint was scored separately; repeated scoring of the same release varied by 1--5\%. The vertical axis is the per-participant membership AUC: for each target, the probability that a randomly chosen real window's nearest-neighbour distance to the background release exceeds another randomly chosen window's distance to the target-including release, with ties counted as one-half. Points are medians and vertical lines interquartile ranges over the 26 targets; the horizontal line marks 0.5. This statistic compares each target-including release with the background release and is not the rank statistic of Table~\ref{tab:benchmark} and Fig.~\ref{fig:roc}, which could not be recalculated for these checkpoints. CGM-FM is not shown because target-including CGM-FM models were trained only at the final budget. Each setting comes from one training run.}
\label{fig:dimts_steps}
\end{figure}
\clearpage
\begin{figure}[p]\centering
\includegraphics[width=\linewidth]{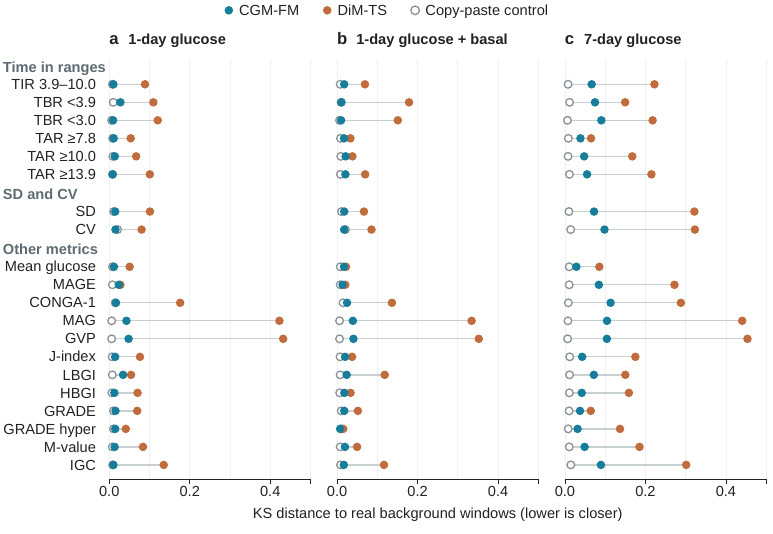}
\caption{Distribution agreement across release configurations. KS distances between synthetic and real background windows for the 20 core CGM metrics in one-day glucose (a), one-day glucose with basal insulin (b) and seven-day glucose (c). Each comparison uses 5,741 real and 5,741 synthetic windows; open circles denote the copy-paste control. Additional seven-day metrics and the 13 supplementary battery metrics are reported in source data.}
\label{fig:supp_ks}
\end{figure}
\clearpage
\begin{figure}[p]\centering
\includegraphics[width=\linewidth]{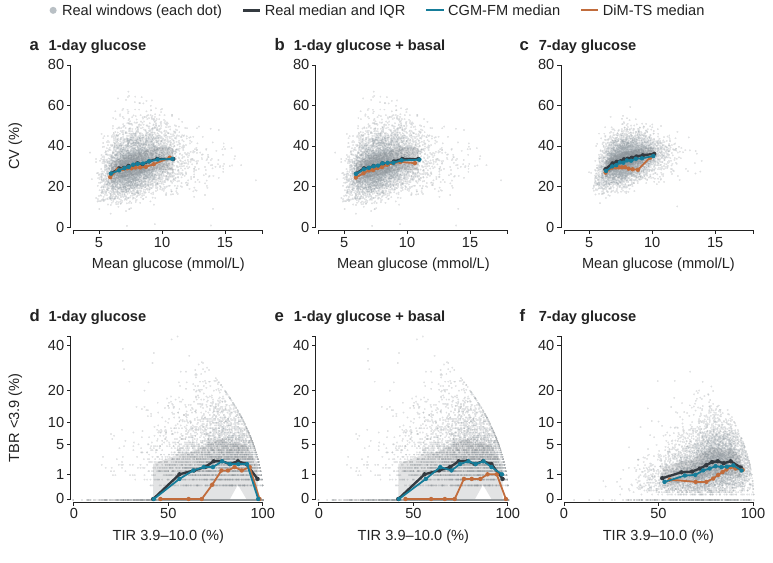}
\caption{Joint CGM phenotypes across configurations. Mean glucose versus CV (a--c) and TIR versus TBR below 3.9 mmol/L (d--f; square-root vertical scale). Grey dots show all 5,741 real background windows. Lines join medians within up to ten equal-frequency bins of the horizontal variable, computed separately for each set; the grey band is the real interquartile range.}
\label{fig:supp_joint}
\end{figure}
\clearpage
\input{sections/generated/figure_ablation}
\clearpage
\section*{Sensitivity to the real reference population}
Replacing the 475-participant background reference with all 506 participants (6,072 windows) changed the KS distance of any core metric by at most 0.014 (Supplementary Table~S2).
\begin{table}[ht]\centering\small
\caption{Largest core-metric KS change when using all 506 participants as the real reference.}
\begin{tabular}{lrrr}\toprule Configuration & CGM-FM & DiM-TS & Copy-paste \\\midrule

1 day, glucose & 0.0102 & 0.0078 & 0.0139 \\
1 day, glucose + basal & 0.0127 & 0.0081 & 0.0139 \\
7 days, glucose & 0.0106 & 0.0097 & 0.0123 \\
\bottomrule\end{tabular}\end{table}

\section*{Source data}
Source tables provide per-metric sample size, missing-value count, mean, SD, median, quartiles, zero proportion, KS distance and Wasserstein distance for all configurations and evaluated releases. The patient table contains the anonymized figure identifier, source dataset, selection group, pair and phenotype percentile. Membership and transformation tables preserve all target observations. Full-cohort means and medians for the one-day configurations were checked against 528 stored summary statistics with relative and absolute tolerance $10^{-9}$. Figures are reproducible from per-window metrics and patient-level audit outputs.
\clearpage
\endgroup

%% file: sections/generated/figure_ablation.tex
\begin{figure}[!htbp]
\centering
\includegraphics[width=0.6\linewidth]{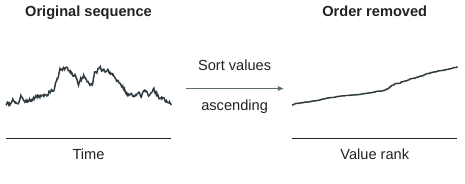}
\caption{Temporal-order removal used to locate the membership signal in DiM-TS releases.
Readings are arranged in ascending order within each window and channel, and the horizontal axis changes from time to value rank. The operation preserves all values, and therefore the mean, standard deviation (SD), coefficient of variation (CV) and time in glucose ranges, but discards the original chronology, so event timing and duration can change. The same operation is applied to the real target windows and to every synthetic release before the audit is repeated. Transformation recipes and DiM-TS detection counts are reported in Table~\ref{tab:transformations}.}
\label{fig:temporal}
\end{figure}